\documentclass[aps, prd, preprint, unsortedaddress]{revtex4-2}

\usepackage[utf8]{inputenc}

\usepackage{amsmath} \usepackage{amsfonts} \usepackage{amssymb}
\usepackage[dvipsnames]{xcolor}
\usepackage{graphicx}
\usepackage{multirow}
\usepackage{epstopdf}
\usepackage[normalem]{ulem}

\usepackage{natbib}
\usepackage{verbatim}
\usepackage{tabularx}
\usepackage{array}
\usepackage{float}
\usepackage{placeins}
\usepackage{tikz}
\usetikzlibrary{arrows.meta,calc}

\usepackage[hidelinks]{hyperref}
\usepackage{booktabs}

\newcommand{\eq}[1]{Eq.~(\ref{#1})}

\newcommand{\sref}[1]{Section~\ref{#1}}
\newcommand{\tref}[1]{TABLE~\ref{#1}}
\newcommand{\fref}[1]{FIG.~\ref{#1}}
\newcommand{\aref}[1]{Appendix~\ref{#1}}
\newcommand{\wrap}{\operatorname{wrap}}

\newcommand{\vpq}{v_{\rm PQ}}
\newcommand{\poff}{\phi_{{\rm off},0}}
\newcommand{\elat}{\epsilon_{\rm lat}}
\newcommand{\Pvac}{P^{\rm lat}_{\rm vac}}
\newcommand{\Aamp}{\mathcal{A}}
\newcommand{\reff}{r_{\rm eff}}

\begin{document}

\title{Impact of an Initial Field Bias on Global-String Formation and
the Prospective Axion Vacuum Distribution}

\author{Atakan Tunçel}
\email{atakantuncel@iyte.edu.tr}
\affiliation{Department of Physics, Izmir Institute of Technology,
Gülbahçe, Urla 35430, Izmir, Türkiye}

\author{Saya Mahmoudi}
\affiliation{Department of Physics, Izmir Institute of Technology,
Gülbahçe, Urla 35430, Izmir, Türkiye}

\author{Hyukjung Kim} 
\affiliation{Lunit Inc., Gangnam-daero, Gangnam-gu, Seoul 06241, South Korea }

\author{Alpcan Bahar}
\affiliation{Department of Physics, Izmir Institute of Technology,
Gülbahçe, Urla 35430, Izmir, Türkiye}

\author{Sang Hui Im}
\affiliation{ Particle Theory and Cosmology Group, Center for Theoretical Physics of the Universe, Institute for Basic Science (IBS), Daejeon 34126, South Korea}

\author{Wan-Il Park}
\affiliation{Division of Science Education and Institute of Fusion Science,
Jeonbuk National University, Jeonju 54896, South Korea}

\author{Heeseung Zoe}
\email{heeseungzoe@iyte.edu.tr}
\affiliation{Department of Physics, Izmir Institute of Technology,
Gülbahçe, Urla 35430, Izmir, Türkiye}

\date{\today}

\begin{abstract}
We investigate post-inflationary Peccei--Quinn (PQ) symmetry breaking in the presence of an initial homogeneous displacement of the PQ field  and spatial fluctuations. The displacement favors angular alignment, whereas the fluctuations promote angular dispersion and string formation. Using three-dimensional \texttt{CosmoLattice} simulations, we study this competition for initial displacement-to-fluctuation ratios $r_{\rm off}\simeq0.01$, $0.04$, $0.09$, and $0.9$. During the early linear evolution, the displacement grows relative to the fluctuations. While it is still small compared with them, the coherence and the aligned-sector occupation grow linearly with the displacement, whereas the string density falls only quadratically. The angular localization continues to grow during the subsequent nonlinear evolution: for $r_{\rm off}\simeq0.04$ and $0.09$, the coherence reaches on average $2.5$--$2.8$ times the value expected from the linear stage. For $r_{\rm off}\simeq0.04$, the string density is only $7$--$27\%$ lower than for $r_{\rm off}\simeq0.01$, whereas the coherence-weighted occupation of the preferred sector is $3.5$--$7.7$ times larger, in each of four fluctuation realizations. For $r_{\rm off}\simeq0.09$, the string network decays to a few loops, and for $r_{\rm off}\simeq0.9$, it does not form. Thus, a displacement well below the fluctuation amplitude can substantially localize the angular distribution while only mildly suppressing the strings, whereas a larger displacement also suppresses or prevents string formation. If maintained until the QCD epoch, such a localized configuration with few remaining strings may help alleviate the axion domain-wall problem without explicit PQ breaking at late times.
\end{abstract}

\maketitle
\newpage

\section{Introduction}
\label{sec:introduction}

The Peccei--Quinn (PQ) mechanism solves the strong CP problem by promoting the QCD vacuum angle to a dynamical field, the axion, which arises as the phase of a complex PQ scalar~\cite{Peccei:1977hh,Peccei:1977ur,Weinberg:1977ma,Wilczek:1977pj}. If the PQ symmetry is broken after inflation without a preferred angular direction on large scales, a network of global strings can form. At the QCD epoch, the axion potential develops $N_{\rm DW}$ degenerate minima, and each string becomes attached to $N_{\rm DW}$ domain walls. For $N_{\rm DW}>1$, the resulting string--wall network can persist and eventually dominate the energy density of the universe. This is the axion domain-wall problem~\cite{Sikivie:1982qv,Hiramatsu:2010yn,Hiramatsu:2012sc,DiLuzio:2020wdo,OHare:2024nmr}.

Proposed solutions typically introduce additional ingredients in the PQ or axion sector. An additional PQ-breaking contribution to the axion potential can lift the degeneracy of the vacua and drive the network to collapse~\cite{Sikivie:1982qv}. Such a contribution may originate from Planck-suppressed operators~\cite{Hiramatsu:2012sc,Ringwald:2015dsf}, instanton effects associated with an additional gauge sector that confines below $\Lambda_{\rm QCD}$~\cite{Caputo:2019wsd}, or a temporary interaction induced by the nonzero expectation value of a light scalar~\cite{Hao:2025kcz}. These contributions must be sufficiently suppressed, appropriately aligned, or absent at late times to preserve the PQ solution to the strong CP problem~\cite{Barr:1992qq,Holman:1992us}. Alternatively, a thermal potential induced by PQ-violating couplings to Standard Model fields can drive the axion toward a unique high-temperature minimum before the QCD potential becomes important~\cite{Zhang:2023gfu}. 
String and domain-wall formation may also be avoided altogether by preventing the restoration of the PQ symmetry after inflation, through a negative effective mass at the origin induced by portal couplings of negative sign, either to thermal or nonthermal particles~\cite{Lee:2025blt} or to additional singlet scalars with nonzero field values~\cite{Nakagawa:2025suc}.

We consider a different possibility for suppressing a persistent network, which modifies neither the PQ nor the QCD potential during the evolution of interest: a bias in the initial configuration of the PQ field. For this mechanism to be effective, the angular localization established during PQ symmetry breaking must persist until the QCD epoch, and the surviving strings and the regions associated with minority vacua must be sufficiently suppressed. Surviving strings matter because each of them becomes attached to $N_{\rm DW}$ domain walls, while regions occupying minority vacua determine whether extended domain walls can form even in the absence of strings.

The effects of an initial population bias on topological defect formation and evolution have been studied in various contexts. For domain walls of a real scalar field, a population bias in the initial conditions was found to induce network decay~\cite{Coulson:1995nv,Larsson:1996sp}, including when it is imposed on spatially uncorrelated initial field values~\cite{Correia:2014kqa,Correia:2018tty}, and the bias expected for a weakly coupled field displaced by inflationary fluctuations has been quantified~\cite{Casini:2001ai}. Recent three-dimensional lattice simulations in an expanding universe considered a real scalar field initially near the unstable origin, with a small homogeneous displacement superimposed on Gaussian fluctuations with a white-noise spectrum. The resulting population bias was found to induce the decay of initially percolating domain-wall networks, with the annihilation timescale depending on the population bias at the onset of scaling~\cite{Barbini:2026edx}. When the initial fluctuations are instead generated during inflation and correlated on superhorizon scales, the network can remain persistent even for a large population bias~\cite{Gonzalez:2022mcx}. Such correlations were also found to prolong the lifetime of domain-wall networks in the presence of a potential bias~\cite{Kitajima:2023kzu}.

The effects of preferential directions in the initial field distribution on string formation have been investigated using different statistical prescriptions. A bias imposed directly on the phase distribution along the vacuum manifold was found to prevent the formation of infinite strings above a critical value~\cite{Hindmarsh:1994ae,Strobl:1996xp}. The fraction of infinite strings was also found to decrease for sufficiently red power spectra when a homogeneous background representing long-wavelength fluctuations was included in a spatially correlated Gaussian field~\cite{Scherrer:1997dt}. These studies do not follow the dynamical evolution of the scalar field. The evolution of a vortex-string network in the presence of an initial homogeneous displacement was investigated using dissipative ordering dynamics, where the network was found to depart from dynamical scaling and decay more rapidly~\cite{Mondello:1992zz}.

The evolution of a homogeneous scalar field in the presence of spatial fluctuations has also been investigated in various cosmological scenarios. Studies of PQ string formation from inflationary fluctuations have shown that large radial oscillations after inflation can disrupt initial angular coherence and induce string formation~\cite{Gorghetto:2023vqu}. Tachyonic symmetry breaking has been extensively studied for scalar fields initially near the unstable origin, including the effects of an initial homogeneous displacement for a real scalar field and string formation for a complex scalar field~\cite{Felder:2000hj,Felder:2001kt}.

Here, we focus on {\it the interplay between angular localization and global-string evolution} during post-inflationary PQ symmetry breaking. Unlike population-biased domain-wall networks in real scalar field theories, global-string networks involve phase winding on a continuous vacuum manifold. We therefore investigate how angular localization develops from an initial homogeneous displacement in the presence of spatial fluctuations, and how the formation and persistence of global strings may limit its development. As in tachyonic preheating, the PQ field starts near the unstable symmetric origin in a background dominated by its potential energy. Both the homogeneous displacement and the spatial fluctuations are initially small compared with the PQ scale, and the fluctuations are subhorizon, with wavenumbers comparable to the tachyonic instability scale. We introduce a homogeneous displacement with vanishing initial velocity and vary the initial displacement-to-fluctuation ratio $r_{\rm off}$ over the values $0.01$, $0.04$, $0.09$, and $0.9$, while keeping the fluctuation spectrum fixed. Rather than prescribing the angular distribution, we follow its dynamical evolution using three-dimensional \texttt{CosmoLattice} simulations~\cite{Figueroa:2020rrl,Figueroa:2021yhd}, building on previous numerical studies of global-string networks~\cite{Fleury:2015aca,Gorghetto:2018myk,Gorghetto:2020qws,Buschmann:2021sdq,Hindmarsh:2021vih,Kim:2024dtq,Correia:2024cpk}. Compared with these studies, we follow a complex field with a homogeneous displacement through tachyonic symmetry breaking in an expanding background, distinguish the linear response of the sector occupation from the quadratic response of the string density, and find that the localization continues to grow during the subsequent nonlinear evolution. We neither model the generation of the displacement nor include the QCD potential; our study focuses on the field configuration established during PQ symmetry breaking and its possible implications for the QCD epoch.

The paper is organized as follows. In \sref{sec:offset-origin}, we discuss possible origins of the initial displacement. In \sref{sec:framework}, we introduce the observables and two limiting descriptions of the evolution. In \sref{sec:lattice}, we describe the simulations and numerical tests. We present the results in \sref{sec:angular-dynamics} and conclude in \sref{sec:conclusions}. Additional derivations and numerical tests are given in Appendices~\ref{app:coherence-mapping}--\ref{app:realizations}.

\section{Possible origin of the initial homogeneous displacement}
\label{sec:offset-origin}

In the conventional picture of a thermal PQ phase transition, the complex scalar field is initially assumed to have a vanishing homogeneous expectation value in the symmetric phase. This assumption is appropriate for a thermalized, charge-neutral system with restored PQ symmetry, but need not hold in a more general cosmological setting. In particular, a residual coherent component may survive if the field has not fully thermalized. A nonzero conserved $U(1)$ charge can also modify the equilibrium properties of a complex scalar field and, under suitable conditions, favor condensation even at high temperatures~\cite{Kapusta:1981aa}. The initial state of the PQ field may therefore depend on its preceding cosmological evolution.

One possible way to maintain a residual homogeneous component is through the rotational motion of the complex scalar field in field space. Writing the field as
\begin{equation}
 \phi=\rho e^{i\theta},
\end{equation}
the charge density associated with the global $U(1)$ symmetry for a homogeneous field is
\begin{equation}
 j^0\equiv i\left[(\partial_0\phi^*)\phi-\phi^*(\partial_0\phi)\right]
 =2\rho^2\dot{\theta}.
\end{equation}
Thus, a nonzero charge density corresponds to angular motion of the homogeneous field in the complex plane. For a homogeneous field in an expanding universe, the charge density satisfies
\begin{equation}
 \dot j^0+3Hj^0
 =-\frac{\partial V_{\rm br}}{\partial\theta},
\end{equation}
where $H$ is the Hubble parameter and $V_{\rm br}$ denotes any explicitly $U(1)$-breaking contribution to the scalar potential. In the absence of such contributions and charge exchange with other fields, the comoving charge $a^3j^0$ is conserved, where $a$ denotes the cosmological scale factor.

A nonzero charge can be generated dynamically if the scalar field initially lies away from the origin and experiences a torque in the angular direction such as $\partial_\theta V_{\rm br} \neq 0$. Such a torque may arise from explicit $U(1)$-breaking interactions whose strengths or phases evolve with time. This type of dynamics is familiar from the Affleck--Dine mechanism and has also been considered in axion cosmology, notably in axiogenesis and the kinetic misalignment mechanism~\cite{Affleck:1984fy,Co:2019wyp,Co:2019jts,Barenboim:2024xxa}. The interactions responsible for the torque need not remain significant at late times, when explicit PQ breaking must be sufficiently small or appropriately aligned to preserve the solution to the strong CP problem.

The presence of angular momentum affects the radial motion of the homogeneous field. For a given charge density $j^0$, the angular kinetic energy density can be expressed as
\begin{equation}
 \rho^2\dot{\theta}^{\,2}
 =\frac{(j^0)^2}{4\rho^2}.
\end{equation}
This contribution acts as a centrifugal barrier, preventing a homogeneous rotating field with nonzero charge from reaching $\rho=0$ at finite energy. Consequently, even when the radial component evolves toward the origin, rotational motion may help maintain a nonzero displacement. However, the charge density is diluted by expansion, and once spatial fluctuations become important, the charge need not remain entirely in the homogeneous mode.

The evolution can be further complicated by preheating. Parametric resonance can generate large nonthermal fluctuations and restore the symmetry, and the subsequent symmetry breaking can form strings~\cite{Kofman:1995fi,Kofman:1997yn,Tkachev:1998dc}. Even a coherently rotating complex field can become unstable to spatial fluctuations, forming counter-rotating regions and strings~\cite{Fedderke:2025sic}. A nonzero total charge therefore does not guarantee the survival of a coherent homogeneous component, and the relative magnitude of the homogeneous component and the fluctuations at the onset of symmetry breaking is model dependent.

In this work, we do not model the preceding cosmological evolution and instead parametrize the initial configuration of the PQ field near the unstable symmetric origin as
\begin{equation}
\phi(\mathbf{x},t_0)=\poff+\delta\phi(\mathbf{x},t_0),
\end{equation}
where $\poff$ is a homogeneous displacement and $\delta\phi$ represents spatial fluctuations with vanishing mean. We vary $\poff$ while keeping the fluctuation spectrum and amplitude fixed and assume a vanishing initial velocity for the homogeneous component; the effect of a nonzero velocity on the linear evolution is estimated in \aref{app:linear}. The displacement is thus a prescribed field configuration rather than a full description of a rotating, charge-carrying condensate.

\section{Coherence and angular dynamics}
\label{sec:framework}

\begin{figure*}[!tbp]
\centering
\begin{tikzpicture}[
    >=Stealth,
    scale=1.15,
    every node/.style={font=\footnotesize}
]

\def\R{1.3}

\begin{scope}[shift={(8,0)}]
    \begin{scope}
        \clip (0,0) circle (\R);
        \fill[orange!15] (-\R,-\R) rectangle (0,\R);
        \fill[cyan!15] (0,-\R) rectangle (\R,\R);
    \end{scope}
\end{scope}

\foreach \x in {0,4,8}{
    \begin{scope}[shift={(\x,0)}]
        \draw[->] (-1.55,0)--(1.55,0)
            node[right] {$\phi_1$};
        \draw[->] (0,-1.5)--(0,1.55)
            node[above] {$\phi_2$};
    \end{scope}
}

\foreach \x in {0,4}{
    \draw[dashed,gray,shift={(\x,0)}]
        (0,0) circle (\R);
}
\draw[thick,shift={(8,0)}] (0,0) circle (\R);

\pgfmathsetseed{101}
\foreach \i in {1,...,120}{
    \pgfmathsetmacro{\rad}{sqrt(-2*ln(max(rnd,0.001)))}
    \pgfmathsetmacro{\ang}{360*rnd}
    \fill[blue!70!black,opacity=.6]
        ({0.12+0.20*\rad*cos(\ang)},
         {0.20*\rad*sin(\ang)}) circle (.018);
}
\draw[->,red,thick] (0,0)--(.22,0);
\node[red,above right,fill=white,inner sep=1pt] at (.25,.32) {$\poff$};

\begin{scope}[shift={(4,0)}]
    \pgfmathsetseed{121}
    \foreach \i in {1,...,120}{
        \pgfmathsetmacro{\rad}{sqrt(-2*ln(max(rnd,0.001)))}
        \pgfmathsetmacro{\ang}{360*rnd}
        \fill[blue!70!black,opacity=.6]
            ({0.45+0.29*\rad*cos(\ang)},
             {0.29*\rad*sin(\ang)}) circle (.018);
    }
    \draw[->,red,thick] (0,0)--(.5,0);
\end{scope}

\begin{scope}[shift={(8,0)}]
    \pgfmathsetseed{131}
    \foreach \i in {1,...,85}{
        \pgfmathsetmacro{\ang}{60*(rnd+rnd+rnd-1.5)}
        \fill[blue!70!black,opacity=.8]
            (\ang:\R) circle (.035);
    }
    \foreach \i in {1,...,15}{
        \pgfmathsetmacro{\ang}{90+180*rnd}
        \fill[blue!70!black,opacity=.8]
            (\ang:\R) circle (.035);
    }
    \node[font=\scriptsize] at (.65,.35) {sector $0$};
    \node[font=\scriptsize] at (-.65,.35) {sector $\pi$};
\end{scope}

\draw[->,gray,thick] (1.7,.6)--(2.3,.6);
\draw[->,gray,thick] (5.7,.6)--(6.3,.6);

\node at (0,-1.85) {(a) Initial Gaussian field};
\node at (4,-1.85) {(b) Early linear evolution};
\node at (8,-1.85) {(c) Angular occupation};

\end{tikzpicture}

\caption{Schematic evolution of a PQ field with a homogeneous displacement. (a) An initially Gaussian field distribution near the unstable origin. (b) Evolution of the displaced distribution during the early linear regime. (c) An illustrative angular distribution near the vacuum manifold $|\phi|=\vpq$, divided into two sectors for $N_{\rm DW}=2$. The dots represent field values at different spatial positions. The QCD potential is not included.}

\label{fig:pq-angular-schematic}
\end{figure*}
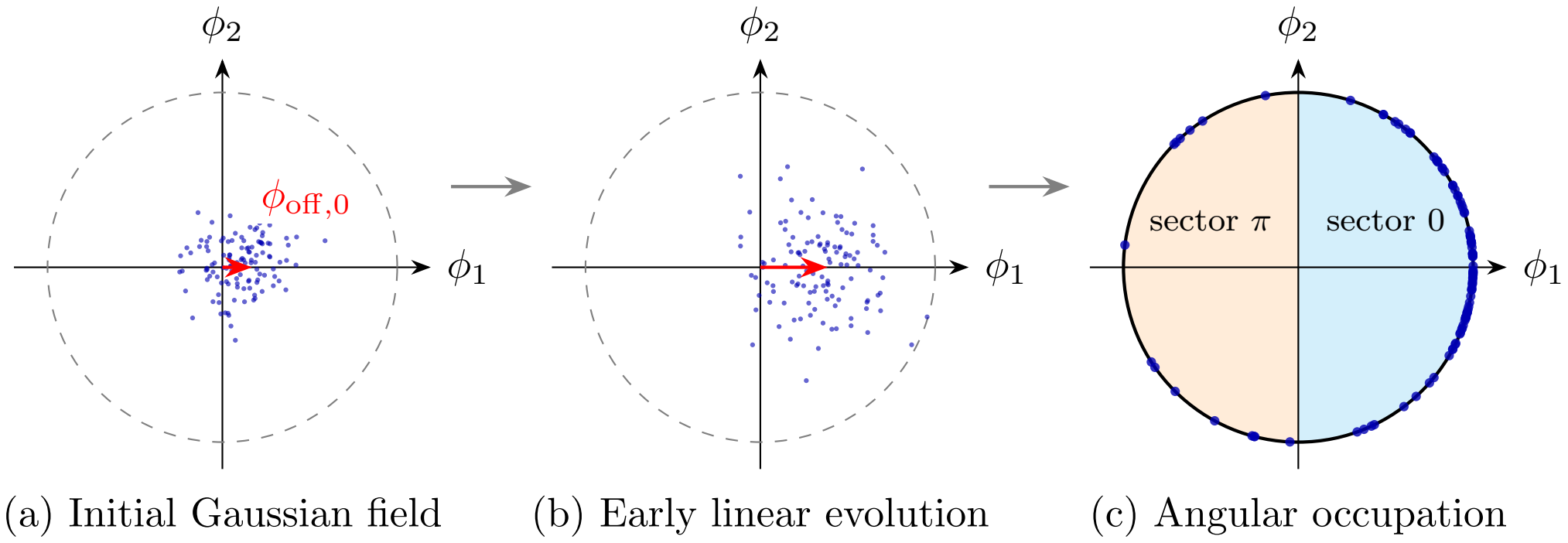

We consider a complex Peccei--Quinn (PQ) field that evolves from a configuration near the unstable symmetric origin, with spatial fluctuations and a possible homogeneous displacement. \fref{fig:pq-angular-schematic} illustrates the evolution in field space. An initially Gaussian distribution evolves away from the origin and eventually approaches the vacuum manifold, where its angular distribution can be characterized in terms of sectors associated with prospective QCD vacua.

\subsection{Coherence and prospective vacuum occupation}
\label{subsec:observables}

We write the complex PQ field in terms of two canonically normalized real components, $\phi_1$ and $\phi_2$, or, equivalently, its radial amplitude $\rho$ and phase $\theta$:
\begin{equation}
\phi(\mathbf{x},t)=\frac{\phi_1(\mathbf{x},t)+i\phi_2(\mathbf{x},t)}{\sqrt{2}}=\rho(\mathbf{x},t)e^{i\theta(\mathbf{x},t)},
\label{eq:pq-field}
\end{equation}
where $\mathbf{x}$ is the comoving position and $t$ is cosmic time. The $U(1)$-symmetric potential is
\begin{equation}
V(\phi)=\frac{\lambda}{4}\left(|\phi|^2-\vpq^2\right)^2,\qquad |\phi|^2=\frac{\phi_1^2+\phi_2^2}{2},
\label{eq:pq-potential}
\end{equation}
with quartic coupling $\lambda>0$ and vacuum manifold $|\phi|=\vpq$. In this normalization, the squared mass of the canonically normalized radial excitation at the minimum is $m_\rho^2=\lambda\vpq^2$, whereas each Cartesian component has squared mass $-\lambda\vpq^2/2$ at the origin. The origin is therefore unstable. The phase $\theta$ is defined modulo $2\pi$, but becomes undefined at $\rho=0$, in particular along string cores. A homogeneous displacement corresponds to a spatially uniform contribution to $\phi$ in a chosen direction of the complex plane.

We use $\langle\cdot\rangle$ to denote a spatial average over the comoving simulation volume at fixed time. The root-mean-square (RMS) fluctuation around the spatial mean is defined by
\begin{equation}
\phi_{\rm rms}^2=\left\langle\left|\phi-\langle\phi\rangle\right|^2\right\rangle=\frac12\left[\operatorname{Var}(\phi_1)+\operatorname{Var}(\phi_2)\right],
\label{eq:total-rms}
\end{equation}
where $\operatorname{Var}$ denotes the spatial variance of a real field component. We characterize the magnitude of the homogeneous component relative to these fluctuations by
\begin{equation}
\epsilon=\frac{|\langle\phi\rangle|}{|\langle\phi\rangle|+\phi_{\rm rms}}.
\label{eq:epsilon-definition}
\end{equation}
Values of $\epsilon$ near zero indicate a fluctuation-dominated configuration, while $\epsilon$ approaches unity when the spatial mean dominates. In the simulations, the corresponding estimator $\elat$ is computed directly from the Cartesian field components. It does not require assigning a phase near the origin, where the angular variable is ill-defined. We refer to this quantity as the coherence, although it measures the relative amplitude of the spatial mean rather than the occupation of a particular angular interval.

Although the QCD potential is absent from our simulations, we can divide the angular circle into sectors that would be associated with its distinct minima. For a domain-wall number $N_{\rm DW}$, the $N_{\rm DW}$ equal sectors each have angular width $2\pi/N_{\rm DW}$, or half-width $\Delta_{\rm vac}=\pi/N_{\rm DW}$. For a sector centered at $\theta=0$, we define the occupation fraction
\begin{equation}
\Pvac=\frac{1}{N_{\rm lat}}\sum_{\mathbf{x}}\Theta\!\left[\Delta_{\rm vac}-\left|\wrap\bigl(\theta(\mathbf{x})\bigr)\right|\right],
\label{eq:lattice-score}
\end{equation}
where $\wrap(\theta)$ maps an angle into $(-\pi,\pi]$, $N_{\rm lat}$ is the total number of lattice sites, and $\Theta$ is the Heaviside step function. Thus $\Pvac$ is the fraction of lattice sites whose phases lie in the chosen interval; it does not imply that the QCD potential has already selected a vacuum. We focus on $N_{\rm DW}=2$, for which each sector is a semicircle and a uniform angular distribution gives $\Pvac=1/2$. We choose the reference axis along the initial displacement when it is nonzero, and retain the same axis for the corresponding zero-displacement configuration.

The orientation of the QCD sectors need not coincide with that of the homogeneous field. For $\langle\phi\rangle\ne0$, we define the mean-field direction by
\begin{equation}
\langle\phi\rangle=|\langle\phi\rangle|e^{i\bar\theta}.
\label{eq:mean-direction}
\end{equation}
The occupation $\Pvac(\theta_0)$ of a sector centered at $\theta_0$ is obtained from \eq{eq:lattice-score} by replacing $\theta(\mathbf{x})$ with $\theta(\mathbf{x})-\theta_0$. Its orientation relative to the mean field is therefore $\theta_0-\bar\theta$. For $N_{\rm DW}=2$, the occupations of the two opposite sectors are complementary, $\Pvac(\theta_0+\pi)=1-\Pvac(\theta_0)$. Equivalently, in terms of the normalized angular probability density $\mathcal P_{\rm lat}(\theta)$,
\begin{equation}
\int_{-\pi}^{\pi}d\theta\,\mathcal P_{\rm lat}(\theta)=1,\qquad \Pvac=\int_{-\Delta_{\rm vac}}^{\Delta_{\rm vac}}d\theta\,\mathcal P_{\rm lat}(\theta),
\label{eq:phase-pdf-lattice}
\end{equation}
where the second relation applies to the sector centered at zero. Unlike $\epsilon$, the sector occupation depends on the orientation of the chosen interval and on the shape of the angular distribution.

For a compact characterization that incorporates both the spatial mean and the angular population, we introduce the coherence-weighted occupation
\begin{equation}
S_{\rm lat}=\elat\,\Pvac.
\label{eq:S-definition}
\end{equation}
It is appreciable when both the homogeneous component and the occupation of the selected sector are large, and satisfies $0\le S_{\rm lat}\le\min(\elat,\Pvac)$. This quantity is a descriptive measure of the pre-QCD configuration. It is neither a probability of domain-wall formation nor a measure of spatial connectivity.

A sector's volume fraction alone does not determine whether the regions outside it form a connected network. Earlier analyses of biased domain walls used percolation arguments for independent sites~\cite{Lalak:1993ay,Lalak:1994qt,Coulson:1995nv}, for which the critical occupation on a simple cubic lattice is $p_c\simeq0.31$~\cite{Wang2013}. We use $S_{\rm ref}=0.7\simeq1-p_c$ only as an illustrative benchmark: independent-site results do not apply directly to $S_{\rm lat}$, which is a product of two observables in a spatially correlated field~\cite{Scher:1970}.

\subsection{Gaussian field with an offset}
\label{subsec:gaussian}

While the field remains sufficiently close to the unstable origin, its equations of motion can be linearized. An initially Gaussian fluctuation ensemble then remains Gaussian, although the homogeneous component and the fluctuations need not grow at the same rate. In this regime, their relative amplitude determines both the angular-sector occupation and the ensemble-averaged density of field zeros. The linear mode evolution is described in \aref{app:linear}.

Consider a statistically homogeneous and spatially isotropic complex Gaussian field whose fluctuations are also rotationally symmetric in field space. We choose the real axis along the mean field. The two Cartesian components then have independent Gaussian fluctuations with equal standard deviation $\phi_{\rm rms}$ and mean values $\sqrt2|\langle\phi\rangle|$ and zero, respectively. Introducing the ratio $r=|\langle\phi\rangle|/\phi_{\rm rms}$, the sector centered on the mean for $N_{\rm DW}=2$ corresponds to $\phi_1>0$. Its expected occupation is
\begin{equation}
P_{\rm vac}^{\rm G}=\frac12\left[1+\operatorname{erf}(r)\right],
\label{eq:P-gauss}
\end{equation}
where G denotes the Gaussian prediction. In the same approximation, $\epsilon^{\rm G}=r/(1+r)$ and $S^{\rm G}=\epsilon^{\rm G}P_{\rm vac}^{\rm G}$.

In three spatial dimensions, the zeros of a smooth complex field generically form lines. These lines correspond to global strings when the phase winds nontrivially around them. For a differentiable, statistically isotropic Gaussian field with independent and identically distributed component fluctuations, the mean zero-line length per comoving volume is~\cite{Berry:2000}
\begin{equation}
\frac{\ell}{V}=\frac{\langle k^2\rangle}{3\pi}\,e^{-r^2},
\label{eq:zero-density}
\end{equation}
where $\langle k^2\rangle$ is the mean squared comoving wave number weighted by the fluctuation power spectrum. The factor $e^{-r^2}$ reflects the lower probability that both components vanish when the mean field is displaced from the origin. This is a prediction for the Gaussian regime and does not assume that the later string network obeys Gaussian statistics.

For a small displacement, $r\ll1$, \eq{eq:P-gauss} and \eq{eq:zero-density} give
\begin{equation}
\begin{aligned}
P_{\rm vac}^{\rm G}(r)&=\frac12+\frac{r}{\sqrt{\pi}}+\mathcal O(r^3),\\
\frac{\ell(r)}{\ell(0)}&=1-r^2+\mathcal O(r^4).
\end{aligned}
\label{eq:gaussian-small-offset}
\end{equation}
The preferred-sector occupation therefore responds at linear order in $r$, whereas the reduction of the ensemble-averaged zero-line density begins at quadratic order. The different leading powers also follow from symmetry. For a fixed reference sector, reversing the direction of the homogeneous displacement interchanges the occupations of opposite sectors, but does not change the expected total length of field zeros. In an individual finite-volume realization, however, fluctuations can obscure the ensemble-averaged behavior.

\subsection{Free angular evolution}
\label{subsec:stringless}

Once the radial field has relaxed close to the vacuum manifold, its phase can evolve approximately independently in regions sufficiently far from string cores. Neglecting variations of the radial amplitude and its gradients, the angular equation of motion becomes
\begin{equation}
\ddot\theta+3H\dot\theta-\frac{1}{a^2}\nabla^2\theta\simeq0,
\label{eq:angular-eom}
\end{equation}
where $a(t)$ is the cosmological scale factor, $H=\dot a/a$, and the spatial derivatives are taken with respect to comoving coordinates. For freely propagating modes well inside the Hubble horizon, the oscillation amplitude redshifts approximately as $a^{-1}$. If these modes dominate the phase fluctuations and the angular distribution remains narrow and approximately Gaussian, its variance scales as
\begin{equation}
\sigma^2(a)=\sigma_0^2\left(\frac{a_0}{a}\right)^2,
\label{eq:sigma-redshift}
\end{equation}
where $a_0$ and $\sigma_0$ refer to the beginning of this free-evolution regime. This estimate does not generally apply to superhorizon modes, the initial evolution near the symmetric origin, or regions where strings and radial excitations remain important.

\section{Three-dimensional lattice simulations}
\label{sec:lattice}

We describe the initial conditions, numerical evolution, and observables used to study angular localization and global-string formation in three dimensions, together with tests of the numerical accuracy and of the sensitivity to lattice resolution, box size, and fluctuation realization.

\subsection{Initial conditions and residual coherence}
\label{subsec:initial-conditions}

At the initial cosmic time $t_0$, we decompose the complex PQ field into a homogeneous displacement and spatial fluctuations,
\begin{equation}
\phi(\mathbf{x},t_0)=\poff+\delta\phi(\mathbf{x},t_0),\qquad \langle\delta\phi(\mathbf{x},t_0)\rangle=0,
\label{eq:initial-decomposition}
\end{equation}
where the average is taken over the periodic simulation volume. Because the potential is invariant under global $U(1)$ rotations, we take $\poff$ to be real and nonnegative without loss of generality. We characterize its magnitude relative to the initial root-mean-square (RMS) fluctuations by
\begin{equation}
r_{\rm off}\equiv\frac{|\poff|}{\phi_{{\rm rms},0}},\qquad \phi_{{\rm rms},0}^2\equiv\left\langle|\delta\phi(\mathbf{x},t_0)|^2\right\rangle.
\label{eq:offset-ratio}
\end{equation}
The displacement may represent a surviving coherent component or the nearly uniform contribution of a mode whose wavelength exceeds the simulation volume. We assume that any earlier correction to the effective potential that stabilized the symmetric origin has become negligible by $t_0$.

Using the same initial fluctuation realization in every run, we consider
\begin{equation}
\frac{\poff}{\vpq}=10^{-3},\quad 10^{-4},\quad 5\times10^{-5},\quad 10^{-5}.
\label{eq:offset-set}
\end{equation}
The measured RMS fluctuation amplitude is $\phi_{{\rm rms},0}\simeq1.13\times10^{-3}\,\vpq$, corresponding to $r_{\rm off}\simeq0.89$, $0.089$, $0.044$, and $0.0089$, respectively. We also perform a zero-offset control run with the identical resolved fluctuations, providing a reference without an imposed preferred direction. Within this fixed fluctuation realization, differences among the runs can therefore be attributed to the imposed offsets. To assess the dependence on the fluctuation realization, the runs with $\poff/\vpq=10^{-4}$, $5\times10^{-5}$, and $10^{-5}$ were repeated with three additional random seeds (\aref{app:realizations}).

The finite box cannot represent Fourier modes with wavelengths greater than its side length $L$. Although sufficiently long-wavelength modes could contribute an approximately uniform displacement across the box, modes with wavelengths only moderately larger than $L$ would also produce spatial gradients and correlations. Such effects are absent from our prescribed homogeneous offset.

\subsection{Evolution and numerical measurements}
\label{subsec:lattice-evolution}

We evolve the Cartesian field components $\phi_1$ and $\phi_2$ using \texttt{CosmoLattice}~\cite{Figueroa:2020rrl,Figueroa:2021yhd}. From the PQ potential in \eq{eq:pq-potential}, their equations of motion are
\begin{equation}
\ddot\phi_i+3H\dot\phi_i-\frac{1}{a^2}\nabla^2\phi_i+\frac{\lambda}{4}\left(\phi_1^2+\phi_2^2-2\vpq^2\right)\phi_i=0,\qquad i=1,2,
\label{eq:lattice-eom}
\end{equation}
where $a$ is the scale factor, $H=\dot a/a$ is the Hubble rate, overdots denote cosmic-time derivatives, and $\nabla$ acts on comoving coordinates. The expansion is evolved self-consistently from the Friedmann equations, with the energy density and pressure obtained by spatially averaging those of the PQ field. Initially the field lies close to the unstable origin, where the potential energy $V(0)=\lambda\vpq^4/4$ dominates. We set $\vpq/m_{\rm Pl}=0.1$, where $m_{\rm Pl}$ is the reduced Planck mass. The resulting initial ratio of the Hubble rate to the radial mass is
$H/m_\rho=\vpq/(\sqrt{12}\,m_{\rm Pl})\simeq0.029$.
This choice fixes the expansion scale of the simulation and is not derived from a particular cosmological model. The setup describes a PQ field whose potential energy dominates the background at the onset of symmetry breaking, as in tachyonic preheating, rather than a thermal transition in a radiation-dominated universe. Because each run sources its own expansion, the runs reach slightly different scale factors at the same $\tau$; the $10^{-3}\,\vpq$ run ends near $a\simeq6.3$ and the others at $a\simeq6.8$--$7.1$. Tables compare the runs at equal $\tau$, whereas the figures are plotted against $a$, and the ordering of the observables with the offset is the same in both.

For the \texttt{CosmoLattice} program units, we choose $f_*=\vpq$ and $\omega_*=\sqrt\lambda\,\vpq$, set $\lambda=1$, and use the time exponent $\alpha=1$. The dimensionless time $\tau$, defined through $d\tau=\omega_*dt/a$, is conformal time measured in units of $\omega_*^{-1}$. A prime denotes differentiation with respect to $\tau$; with $\mathcal H=a'/a$, the physical Hubble rate is $H=\omega_*\mathcal H/a$. Comoving lengths and wave numbers below are given in the corresponding dimensionless program units. With these choices, $m_\rho=\omega_*$, while the magnitude of the tachyonic mass at the origin is $|m_{\rm tach}|=\omega_*/\sqrt2$.

The initial fluctuations are sampled using the \texttt{CosmoLattice} Fourier-mode prescription, with Rayleigh-distributed amplitudes and random phases~\cite{Figueroa:2020rrl}. Their amplitudes are rescaled by $s=10^{-2}$, and only modes with $k=|\mathbf{k}|\le k_{\rm cut}=1$ are included. The initializer uses the effective frequency $\omega_k=[k^2+\max(m^2,0)]^{1/2}$, where $m^2$ is the mass squared evaluated at the initial background field. Since $m^2<0$ near the origin, the initialized modes have $\omega_k=k$. This is a choice of initial state, since the unstable modes have no oscillatory vacuum at the origin; a different prescription would change the initial amplitudes and velocities of the modes with $k<|m|$, which are subsequently amplified, and would therefore act similarly to a change of the rescaling factor $s$ introduced below. In the continuum approximation, the expected variance is
\begin{equation}
\left(\frac{\phi_{{\rm rms},0}}{\vpq}\right)^2=s^2\left(\frac{\omega_*}{f_*}\right)^2\int_{|\mathbf{k}|\le k_{\rm cut}}\frac{d^3k}{(2\pi)^3}\,\frac{1}{2\omega_k}=\frac{s^2\lambda k_{\rm cut}^2}{8\pi^2},
\label{eq:phi-rms-expected}
\end{equation}
which gives $\phi_{{\rm rms},0}/\vpq\simeq1.125\times10^{-3}$, in agreement with the measured initial value $1.129\times10^{-3}$. The rescaling factor $s$ is a numerical input rather than a prediction of a specific reheating scenario. In the adopted program units, $\lambda$ does not appear explicitly in the field equation, whereas the fluctuation amplitude depends on $s\sqrt\lambda$.

The production simulations use a periodic box with $672^3$ lattice sites, comoving side length $L=168$, and spacing $\Delta x=0.25$. We employ the fourth-order velocity-Verlet (VV4) integrator with time step $\Delta\tau=0.01$ and evolve the fields to $\tau=84$. The fluctuation prescription, random seed, and numerical parameters are identical for all offsets, including the zero-offset control. \tref{tab:run-parameters} summarizes the input parameters.

We calculate $\elat$ from the spatial averages of the Cartesian components at each time step. The sector occupation, $S_{\rm lat}$, the angular distribution, and the string observables are evaluated from three-dimensional configurations saved at $\tau=0$, $12$, $16$, $20$, $30$, $40$, $48$, $56$, $64$, $72$, and $82$, and strings are also identified every $\Delta\tau=2$ (\aref{app:string-identification}); these snapshots and the final configuration provide the production values at $\tau=24$, $36$, $60$, and $84$ in \fref{fig:realizations}. We also store power spectra and two phase slices, at $z=15\,\Delta x$ and $z=L/2$. For the zero-offset control, the same three-dimensional analysis is performed every $\Delta\tau=2$ for $12\le\tau\le80$, with the sector centered on the same direction as for the displaced runs; comparisons of string positions with the control are restricted to the stored slices.

\begin{table}[!tbp]
\centering
\small
\setlength{\tabcolsep}{7pt}
\begin{tabular}{@{}lll@{}}
\toprule
Setting & Symbol & Value \\
\midrule
PQ potential coupling & $\lambda$ & $1$ \\
Expansion scale & $\vpq/m_{\rm Pl}$ & $0.1$ \\
Program scales & $f_*,\omega_*$ & $\vpq,\ \sqrt\lambda\,\vpq$ \\
Time exponent & $\alpha$ & $1$ (conformal time) \\
Lattice sites & $N^3$ & $672^3$ \\
Box length and spacing & $L,\Delta x$ & $168,\ 0.25$ \\
Integrator and time step & VV4, $\Delta\tau$ & VV4, $0.01$ \\
Final simulation time & $\tau_{\max}$ & $84$ \\
Fluctuation amplitude and cutoff & $s,k_{\rm cut}$ & $10^{-2},\ 1$ \\
Common production seed & \texttt{baseSeed} & $9$ \\
Additional seeds & \texttt{baseSeed} & $199995557,\ 154137412,\ 433124128$ \\
 & & (for $\poff/\vpq=10^{-4},\ 5\times10^{-5},\ 10^{-5}$ only) \\
Initial offset & $\poff/\vpq$ & $10^{-3},\ 10^{-4},\ 5\times10^{-5},\ 10^{-5},\ 0$ \\
\bottomrule
\end{tabular}
\caption{Input parameters of the production simulations. Lengths, wave numbers, and times are expressed in the dimensionless program units defined in the text. The zero-offset control uses the same initial fluctuation realization as the nonzero-offset runs.}
\label{tab:run-parameters}
\end{table}

\subsection{Numerical reliability}
\label{subsec:numerical-reliability}

We assess numerical reliability by monitoring the Friedmann constraint, comparing the early field evolution with the linearized solution, testing the string-identification procedure, and varying the lattice resolution and simulation volume. Selected results are summarized in \tref{tab:convergence}, with further details in \aref{app:reliability}. The relative residual of the first Friedmann equation remains below approximately $1.5\times10^{-6}$ in the production runs. The frequency of late-time radial oscillations agrees with the value of $m_\rho$ predicted by the potential to within about $0.5\%$.

For $\poff=5\times10^{-5}\,\vpq$, we performed two additional simulations on $1344^3$ lattices: a resolution test with the same box, half the spacing, and the same continuum fluctuations, and a volume test with $L=336$, the production spacing, and a different fluctuation realization. Their results are summarized in \tref{tab:convergence}. Because the volume test also changes the realization, its differences should not be interpreted as isolated finite-volume corrections or as statistical error estimates.

\begin{table}[!tbp]
\centering
\small
\setlength{\tabcolsep}{7pt}
\begin{tabular}{@{}lll@{}}
\toprule
Check & Quantity & Reported comparison \\
\midrule
Friedmann constraint & relative residual & $\le1.5\times10^{-6}$ (production) \\
Radial oscillations & frequency$/m_\rho$ & $1.002\pm0.004$ \\
Early linear evolution & offset amplification, $\tau\le11$ & within $0.7\%$ \\
Initial string length & Gaussian zero-line prediction & within $0.7\%$ \\
Resolution ($\Delta x/2$) & coherence; string length & $\le2.2\times10^{-3}$; $\le2\%$ \\
Larger box ($2L$) & coherence & $\le0.036$ \\
 & string length, $\tau\le50$; $\tau=80$ & $\lesssim5\%$; $\simeq27\%$ \\
Realizations (4 seeds) & $\sigma_{\rm seed}[\elat]$; $\sigma_{\rm seed}[\Pvac]$ at $\tau_{\max}$ & $0.030,\ 0.083,\ 0.081$; $0.004,\ 0.042,\ 0.072$ \\
\bottomrule
\end{tabular}
\caption{Selected numerical checks. The resolution and larger-box comparisons use $\poff=5\times10^{-5}\,\vpq$. They probe different sources of numerical sensitivity and do not provide ensemble-based uncertainty estimates. The realization row gives the sample standard deviation over four fluctuation realizations for $\poff/\vpq=10^{-4}$, $5\times10^{-5}$, and $10^{-5}$, respectively. See \aref{app:reliability} and \aref{app:realizations} for details.}
\label{tab:convergence}
\end{table}

The interpretation of the string observables also depends on how well the string cores are resolved and on the box size relative to the Hubble scale. Because the physical core width is approximately fixed while the scale factor grows, its comoving width decreases. Accordingly, the core-resolution parameter $m_\rho a\Delta x$ increases from approximately $0.37$ at $\tau=11.2$ to $1.02$ at $\tau=48$ and $1.77$ at $\tau=84$. Over the same interval, the number of Hubble lengths across the simulation box, $L\mathcal H$, decreases to about two. Late-time estimates of string density and network evolution are consequently less robust than observables dominated by the bulk field configuration.

Finally, to assess the dependence on the fluctuation realization, we evolved three additional realizations for $\poff/\vpq=10^{-4}$, $5\times10^{-5}$, and $10^{-5}$, and define $\sigma_{\rm seed}[O](\tau)$ as the sample standard deviation of an observable $O$ over the four runs. The realizations agree to within a few percent at $\tau=12$; the scatter grows during the nonlinear evolution and reaches $4\%$, $15\%$, and $44\%$ of the mean coherence at $\tau_{\max}$ for the three offsets in order of decreasing displacement. The ordering of $\elat$, $\Pvac$, and $S_{\rm lat}$ with the offset nevertheless holds in each realization at every stored time (\aref{app:realizations}). For $10^{-3}\,\vpq$ and the zero-offset control, only the production realization is available, so the separation between the $10^{-5}\,\vpq$ run and the control is established for that realization only. Overall, the analytical comparisons and resolution tests support the early linear evolution and intermediate-time bulk observables, while the late-time string network should be interpreted with greater caution.

\section{Pre-QCD angular population}
\label{sec:angular-dynamics}

We present the numerical results for the evolution of the PQ field from the unstable symmetric origin, focusing on the dependence of its angular distribution and global-string network on the initial homogeneous displacement. We begin with the early, approximately linear evolution, then turn to the later field configurations, string evolution, and energy partition, and finally discuss the implications for the onset of the QCD potential.

\subsection{Angular localization and early-time amplification}
\label{subsec:population-results}

\begin{figure}[!tbp]
\centering
\includegraphics[width=\textwidth]{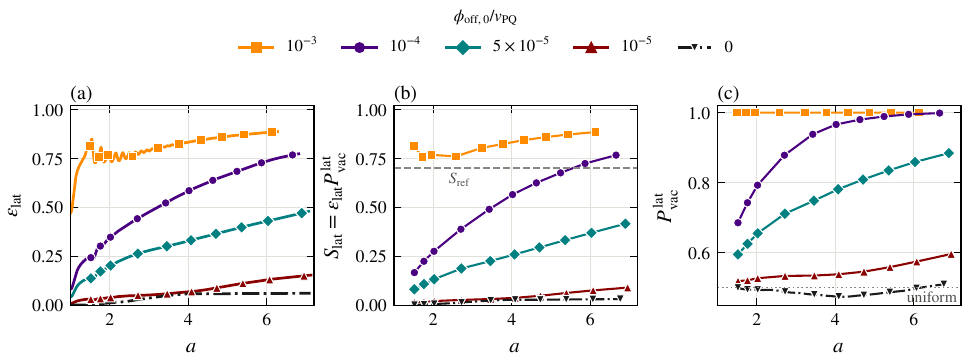}
\caption{Evolution with scale factor of (a) coherence $\elat$, (b) coherence-weighted occupation $S_{\rm lat}=\elat\Pvac$, and (c) sector occupation $\Pvac$ for $N_{\rm DW}=2$. The curves in (a) are obtained from the volume-averaged fields, with the dash-dotted curve denoting the zero-offset control; symbols correspond to stored three-dimensional configurations at $\tau=12$--$82$. The dash-dotted curves in (b) and (c) give the control measured on three-dimensional configurations every $\Delta\tau=2$ for $12\le\tau\le80$, with symbols at the times of the displaced runs. The dashed line in (b) indicates the illustrative reference $S_{\rm ref}=0.7$, not a percolation threshold for the simulated field. The dotted line in (c) gives the occupation of a uniform angular distribution.}
\label{fig:lattice-eps-S}
\end{figure}

\fref{fig:lattice-eps-S} shows the evolution of the coherence, coherence-weighted occupation, and occupation of the sector centered on the initial displacement, and \tref{tab:population} lists their values at $\tau=48$ and $82$. Increasing the displacement leads to a more concentrated angular population. At $\tau=48$, $S_{\rm lat}=0.26$ and $0.04$ for $\poff=5\times10^{-5}$ and $10^{-5}\,\vpq$, respectively, while strings remain present in both runs; for $10^{-4}\,\vpq$, $\Pvac$ has already reached $0.966$, and the $10^{-3}\,\vpq$ run is narrowly localized already at $\tau=12$. For the smallest offset, the coherence at $\tau=48$, $0.069$, is close to the value of about $0.06$ in the zero-offset control, but the two mean fields point in different directions: their components along the offset are $0.052$ and $-0.046\,\phi_{\rm rms}$, a difference much larger than that of the perpendicular components, $-0.012\,\phi_{\rm rms}$. In this realization, the displacement of $10^{-5}\,\vpq$ is therefore resolved from the fluctuation-induced mean field, although the coherence alone does not separate the two. Because the control's mean field points at $\bar\theta\simeq-2.4$~rad, its occupation of the sector centered on the offset direction stays slightly below one half. For the three smaller offsets, the ordering of the observables is reproduced in each additional realization at every stored time, whereas the late-time values vary between realizations, most strongly for the smallest offset (\tref{tab:realization-mean} and \fref{fig:realizations}).

\begin{table}[!tbp]
\centering
\small
\setlength{\tabcolsep}{6pt}
\begin{tabular}{cccccc}
\toprule
$\poff/\vpq$ & $\tau$ & $\elat$ & $S_{\rm lat}$ & $\Pvac$ & $\xi$ \\
\midrule
\multirow{2}{*}{$10^{-3}$} & 48 & 0.824 & 0.824 & 1.000 & 0 \\
 & 82 & 0.885 & 0.885 & 1.000 & 0 \\
\midrule
\multirow{2}{*}{$10^{-4}$} & 48 & 0.585 & 0.565 & 0.966 & 0.193 \\
 & 82 & 0.768 & 0.767 & 0.999 & 0.044 \\
\midrule
\multirow{2}{*}{$5\times10^{-5}$} & 48 & 0.332 & 0.259 & 0.781 & 0.391 \\
 & 82 & 0.470 & 0.416 & 0.884 & 0.376 \\
\midrule
\multirow{2}{*}{$10^{-5}$} & 48 & 0.069 & 0.037 & 0.538 & 0.421 \\
 & 82 & 0.150 & 0.090 & 0.596 & 0.392 \\
\bottomrule
\end{tabular}
\caption{Representative observables at $\tau=48$ and $82$ for the four nonzero displacements in the production realization (seed $9$). Here $\xi$ denotes the string-length density defined in \eq{eq:xi-definition}. The $\tau=82$ values of $\xi$ are indicative because of the finite box size and core resolution (\aref{app:reliability}); the tables of \aref{app:realizations} use the final configuration at $\tau=84$.}
\label{tab:population}
\end{table}

The occupation of a prospective QCD sector also depends on its orientation relative to the mean-field direction $\bar\theta$. At $\tau=48$, $\bar\theta$ differs by less than $0.11$~rad from the offset direction for $\poff\ge5\times10^{-5}\,\vpq$, but is $-0.791$~rad for the smallest offset, as seen in the off-center peaks of \fref{fig:histograms}(c) and in \fref{fig:slices}. Because $\Pvac(\theta_0+\pi)=1-\Pvac(\theta_0)$ and the distributions are nearly symmetric about $\bar\theta$, the occupation is largest for a sector centered on $\bar\theta$ and approximately one half for a perpendicular orientation. At $\tau=82$, $S_{\rm lat}$ exceeds $S_{\rm ref}$ only for the two largest offsets, and only for orientations within approximately $1.46$ and $1.20$~rad of $\bar\theta$, respectively.

Part of this offset dependence originates during the early evolution away from the symmetric origin. In the linear regime, unstable low-momentum modes are amplified more rapidly than the higher-momentum modes contributing to the RMS fluctuation amplitude~\cite{Felder:2000hj,Felder:2001kt}. To quantify the enhancement of the homogeneous displacement relative to the fluctuations, we define
\begin{equation}
\Aamp(\tau)=\frac{\langle\phi\rangle_\parallel(\tau)}{r_{\rm off}\,\phi_{\rm rms}(\tau)},\qquad r(\tau)=\Aamp(\tau)r_{\rm off},\qquad \reff=r(\tau_{\rm end}),
\label{eq:amplification}
\end{equation}
where $\langle\phi\rangle_\parallel$ denotes the mean-field component along the initial displacement, $r_{\rm off}$ is the initial displacement-to-fluctuation ratio, and $\tau_{\rm end}$ is the fiducial end of the linear regime. To estimate the offset-induced component in paired runs, we subtract the corresponding mean of the zero-offset control. This subtraction cleanly separates the imposed displacement during linear evolution, but its interpretation becomes approximate once nonlinear interactions couple the modes.

For the three smaller displacements, the amplification factor follows nearly the same evolution through the linear stage. For the adopted initial spectrum, it reaches $\Aamp_{\rm end}\simeq3.47$ at $\tau_{\rm end}$, in agreement with an independent calculation using the linear mode equations to within $0.7\%$ through $\tau=11$ (\aref{app:linear}). This value is not universal: the initial RMS amplitude includes modes that grow little during the rollout, so both $r_{\rm off}$ and $\Aamp_{\rm end}$ depend on the spectral cutoff. Their product $\reff$, which compares the homogeneous component with the amplified fluctuations, is much less sensitive to this choice and is therefore a more suitable parameter within the linear description. Whether it also characterizes the nonlinear evolution for other initial spectra remains to be tested. The three smaller offsets correspond to $\reff\simeq0.31$, $0.15$, and $0.031$. For $10^{-3}\,\vpq$, the value $\reff\simeq3.1$ is nominal, because the homogeneous field already reaches $0.9\,\vpq$ slightly before $\tau_{\rm end}$ (\aref{app:linear}).

\begin{figure}[!tbp]
\centering
\includegraphics[width=\textwidth]{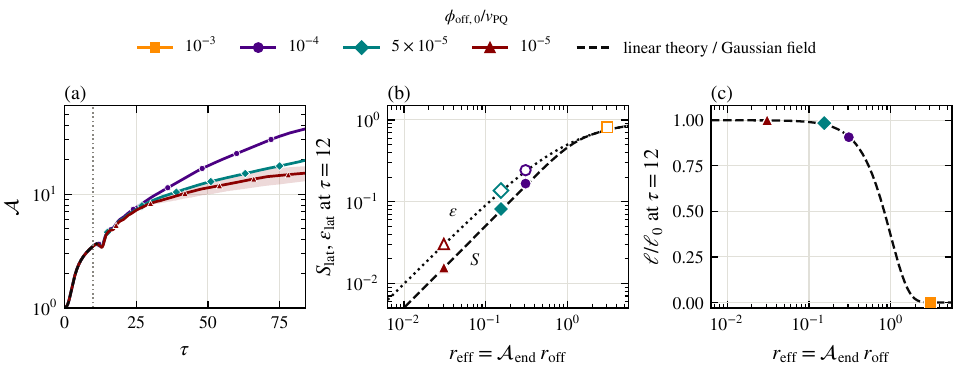}
\caption{Early amplification and its effect on angular occupation and string length. (a) Amplification factor $\Aamp$ from \eq{eq:amplification} for the three offsets with $r_{\rm off}\le0.09$, after subtracting the parallel mean of the zero-offset control. The dashed curve shows the linear-mode calculation of \aref{app:linear}; the dotted line marks $\tau_{\rm end}=9.9$. At $\tau\ge12$, the bands indicate the difference between the perpendicular mean fields of each offset run and the control, divided by $r_{\rm off}\phi_{\rm rms}$, as an estimate of the subtraction uncertainty. (b) Coherence-weighted occupation $S_{\rm lat}$ (filled symbols) and coherence $\elat$ (open symbols), and (c) string length relative to the zero-offset control, measured at $\tau=12$ and plotted against $\reff=\Aamp_{\rm end}r_{\rm off}$, where $\Aamp_{\rm end}=3.47$ for the adopted initial spectrum. In (b), dashed and dotted curves give the Gaussian predictions $S^{\rm G}$ and $\epsilon^{\rm G}=\reff/(1+\reff)$; the dashed curve in (c) is the Gaussian zero-line prediction of \eq{eq:zero-density}, $e^{-\reff^2}$, relative to the zero-offset control. No additional fit parameters are introduced.}
\label{fig:rollout}
\end{figure}

We compare the Gaussian predictions of \sref{subsec:gaussian}, evaluated at $\reff$, with the first configurations analyzed after the rollout, at $\tau=12$, shortly after the end of the linear stage (\fref{fig:rollout}). The measured coherence agrees with the prediction to within about $4\%$ for the three smaller offsets and $8\%$ for $10^{-3}\,\vpq$, for which the homogeneous contribution is already large during the early evolution. The sector occupation and relative string length are also well described. Relative to the zero-offset control, the string lengths at $\tau=12$ are $0.907$ and $0.984$ for $\poff=10^{-4}$ and $5\times10^{-5}\,\vpq$, compared with the Gaussian values $e^{-\reff^2}=0.910$ and $0.977$ [\fref{fig:rollout}(c)]; this tests the quadratic response of the string density directly. Because $\reff$ is evaluated at $\tau_{\rm end}=9.9$, this comparison neglects the evolution between the two times.

The linear response of the sector occupation and the quadratic response of the zero-line density (\sref{subsec:gaussian}) thus explain the different early responses of the angular observables and string abundance. The Gaussian description should not, however, be extended uncritically to later stages.

The later evolution indeed departs from the Gaussian description, in the direction of stronger localization. For $5\times10^{-5}\,\vpq$, the Gaussian predictions at $\reff\simeq0.15$ are $P_{\rm vac}^{\rm G}\simeq0.59$ and $\epsilon^{\rm G}\simeq0.13$, whereas the measured values at $\tau=48$ are $0.78$ and $0.33$; for $10^{-4}\,\vpq$, the predictions at $\reff\simeq0.31$ are $0.67$ and $0.24$, compared with $0.97$ and $0.59$. Averaged over the four realizations, the coherence at $\tau=48$ is $0.37$ and $0.59$ (\tref{tab:realization-mean}), or $2.8$ and $2.5$ times the Gaussian value, respectively; in the production realization the factor is $2.5$ for both offsets. This excess is much larger than the coherence of about $0.06$ in the zero-offset control. It is also robust to the realization dependence of the fluctuation-induced mean: in the twelve runs of the three smaller offsets, the mean-field component perpendicular to the displacement is $0.02$--$0.07\,\phi_{\rm rms}$ at $\tau=48$, and a component of this size along the offset would change $\elat$ by at most about $0.03$ for $5\times10^{-5}\,\vpq$ and $0.01$ for $10^{-4}\,\vpq$. A substantial part of the late-time localization is thus acquired during the nonlinear stage, starting from the asymmetry set by the linear rollout. Possible contributions include phase ordering on increasingly large scales, the redshifting of subhorizon fluctuations, and the decay of the strings. Following the mean field and the fluctuations separately (\fref{fig:meanfield}) and averaging over $\Delta\tau=8$ to remove the radial oscillations, we find that $\langle\phi\rangle_\parallel/\phi_{\rm rms}$ grows between $\tau\simeq20$ and $48$ by a factor of $2.0$ for $5\times10^{-5}\,\vpq$, mostly through an increase of $\langle\phi\rangle_\parallel$ by a factor of $1.9$, and by a factor of $2.7$ for $10^{-4}\,\vpq$, through comparable contributions from an increase of $\langle\phi\rangle_\parallel$ by a factor of $1.8$ and a decrease of $\phi_{\rm rms}$ by $33\%$. This growth occurs while the box contains between $6.5$ and $3.2$ Hubble lengths per side. The $2L$ companion shows a similar growth of the mean field, but how the growth depends on the volume and the initial spectrum remains to be determined in larger simulations.

The minority sector need not be confined to isolated regions even when it occupies a small fraction of the volume. Grouping the sites outside the preferred sector into nearest-neighbor clusters on the periodic lattice, we find that about $99.8\%$ of them belong to a single cluster at $\tau=82$ in both the $5\times10^{-5}$ and $10^{-5}\,\vpq$ runs, and that the largest cluster contains nearly all of them also for $10^{-4}\,\vpq$, even after $S_{\rm lat}$ exceeds $S_{\rm ref}$. Connectedness is not the same as percolation across the volume and does not by itself determine the topology of the walls that would form with a QCD potential. Because the clusters are identified on the unsmoothed site phases, thin structures such as phase waves near the remaining strings also connect minority sites; the connectivity after smoothing over several core radii has not been tested.

\subsection{Angular distributions and global strings}
\label{subsec:pdf-results}

\begin{figure}[!tbp]
\centering
\includegraphics[width=\textwidth]{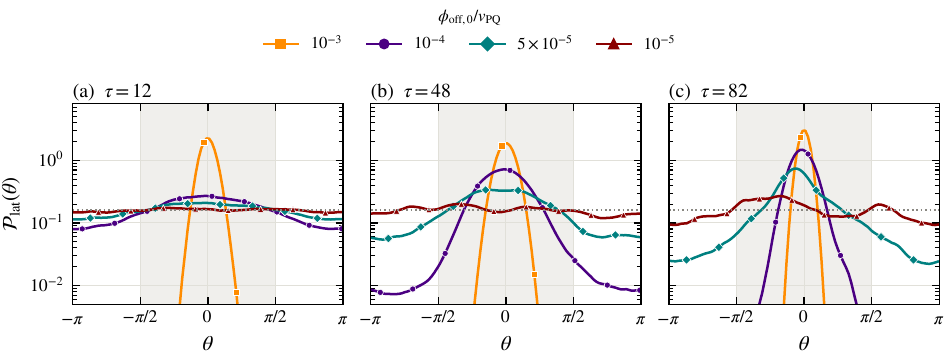}
\caption{Full-volume angular distributions from the $672^3$ field snapshots at (a) $\tau=12$, (b) $48$, and (c) $82$, using $100$ angular bins. The shaded interval indicates the prospective $N_{\rm DW}=2$ sector $|\theta|<\pi/2$ centered on the initial displacement; the dotted line represents a uniform angular distribution. The off-center peaks for the two smallest offsets at $\tau=82$ reflect the drift of the mean-field direction discussed in \sref{subsec:population-results}.}
\label{fig:histograms}
\end{figure}

The angular probability distributions in \fref{fig:histograms} reveal features not contained in a single coherence or sector-occupation measure. For the largest displacement, the phase is already narrowly distributed at $\tau=12$. With $\poff=10^{-4}\,\vpq$, the distribution becomes increasingly concentrated near the preferred direction. For $5\times10^{-5}\,\vpq$, a substantial population remains distributed over other angles, while the $10^{-5}\,\vpq$ case is broader still. The localization varies gradually across the offset scan, rather than separating the runs into two sharply defined classes.

\begin{figure}[!tbp]
\centering
\includegraphics[width=0.85\textwidth]{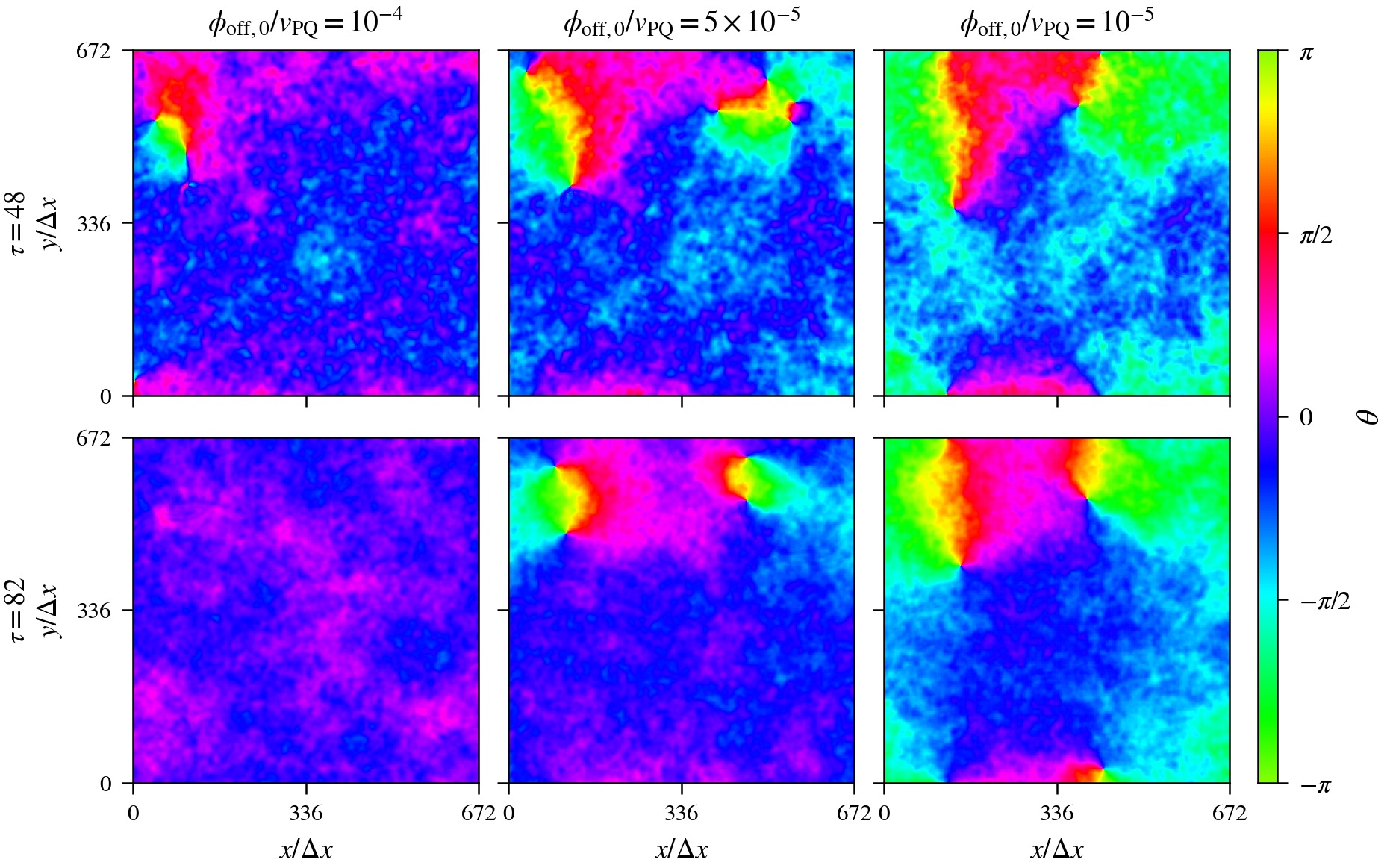}
\caption{Phase $\theta$ in the mid-plane $z=L/2$ at $\tau=48$ (top) and $82$ (bottom) for three initial displacements (columns). Axes are in units of the lattice spacing, and the same color map is used throughout. String piercings appear near points where the phase spans the full color range. No string crosses this plane for $10^{-4}\,\vpq$ at $\tau=82$. The dominant phase in the $10^{-5}\,\vpq$ panels is rotated away from $\theta=0$, as discussed in \sref{subsec:population-results}.}
\label{fig:slices}
\end{figure}

The spatial phase maps in \fref{fig:slices} show how these angular distributions are organized around strings. For the more localized configurations, large regions of the plane have phases close to the preferred direction, and the steepest angular variations occur in comparatively narrow neighborhoods of string intersections. For smaller offsets, substantial phase variations extend farther into the surrounding field. Strings are identified independently from the phase winding around elementary plaquettes, as described in \aref{app:string-identification}.

\begin{figure}[!tbp]
\centering
\includegraphics[width=0.88\textwidth]{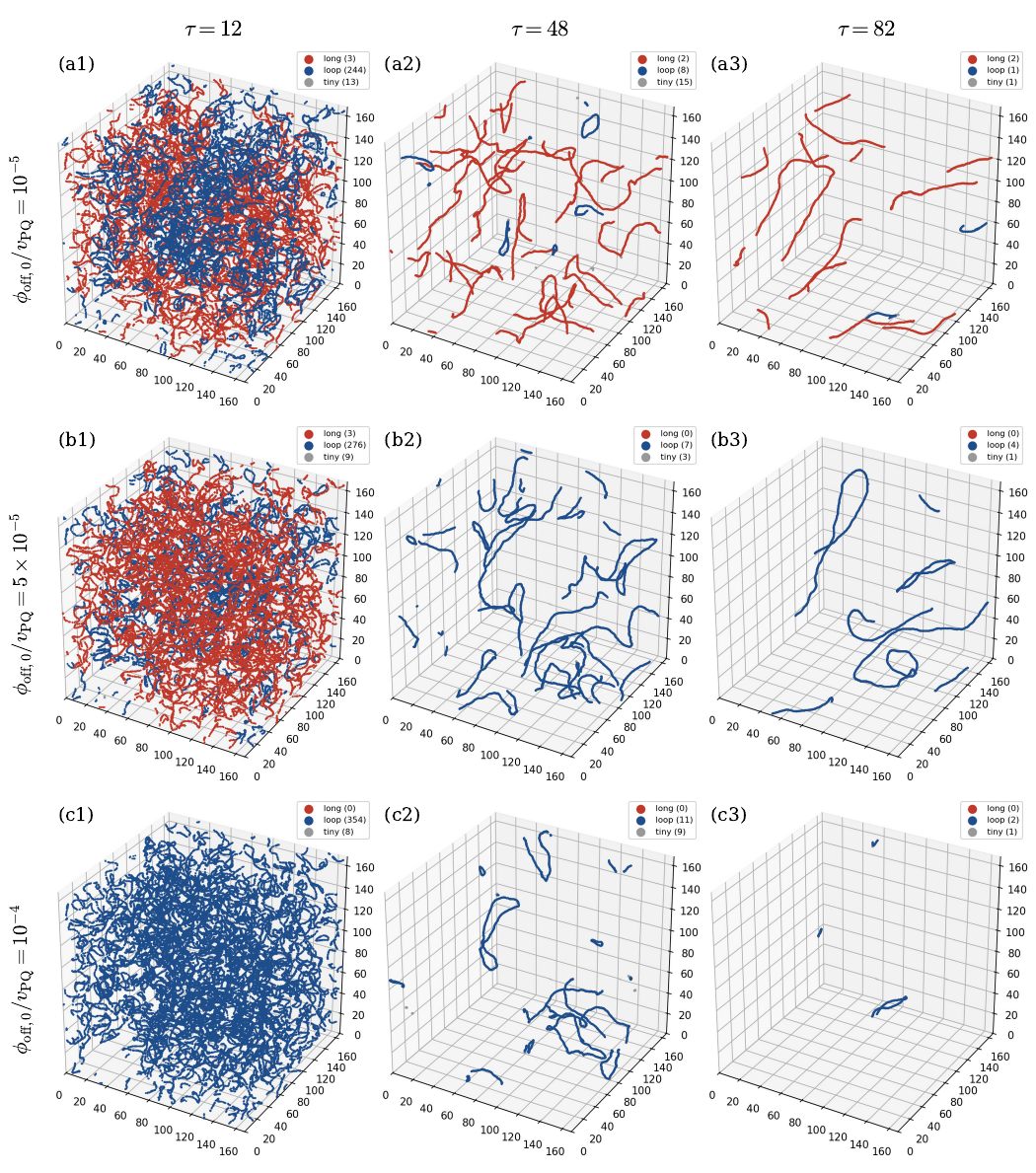}
\caption{Strings in the full production box at $\tau=12$, $48$, and $82$ (columns) for $\poff=10^{-5}$, $5\times10^{-5}$, and $10^{-4}\,\vpq$ (rows), in the production realization. Strings are identified from the phase winding around elementary plaquettes, \eq{eq:plaquette-winding}, on the $672^3$ lattice and joined into individual strings as described in \aref{app:string-identification}. Red curves are strings with nonzero winding around the periodic box, blue curves are closed loops, and gray marks very small loops; the legend in each panel gives the number in each class. Axes are comoving lengths in program units, with $L=168$. The $\tau=82$ panels are subject to the core-resolution and finite-volume limitations discussed in \sref{subsec:numerical-reliability}.}
\label{fig:strings3d}
\end{figure}

The measured string lengths do not follow the same offset dependence as the angular observables. At $\tau=48$, the $5\times10^{-5}$ and $10^{-5}\,\vpq$ runs have $\xi=0.391$ and $0.421$, although their values of $S_{\rm lat}$ differ substantially (\tref{tab:population}). For $10^{-4}\,\vpq$, $\xi$ falls from $0.193$ at $\tau=48$ to $0.044$ at $\tau=82$, when the remaining string length is comparable to or smaller than the box side and $\xi$ describes a few loops rather than a network; no persistent network forms for $10^{-3}\,\vpq$. The same trend appears in the string configurations of \fref{fig:strings3d}. At $\tau=12$, about $60\%$ of the string length in the two smallest-offset runs belongs to strings that wrap around the periodic box, whereas the $10^{-4}\,\vpq$ run contains only closed loops. At $\tau=48$ and $82$, the $10^{-5}\,\vpq$ box still contains two wrapping strings, the $5\times10^{-5}\,\vpq$ box only closed loops, some of them large, and the $10^{-4}\,\vpq$ box only a few small loops. In the production realization, the change between these behaviors at $\tau=12$ thus occurs between $\reff\simeq0.15$ and $0.31$. With only a few long strings per box, four offsets, and no corresponding measurement for the additional realizations, we regard this interval as indicative and do not assign a critical value.

\begin{figure}[!tbp]
\centering
\includegraphics[width=\textwidth]{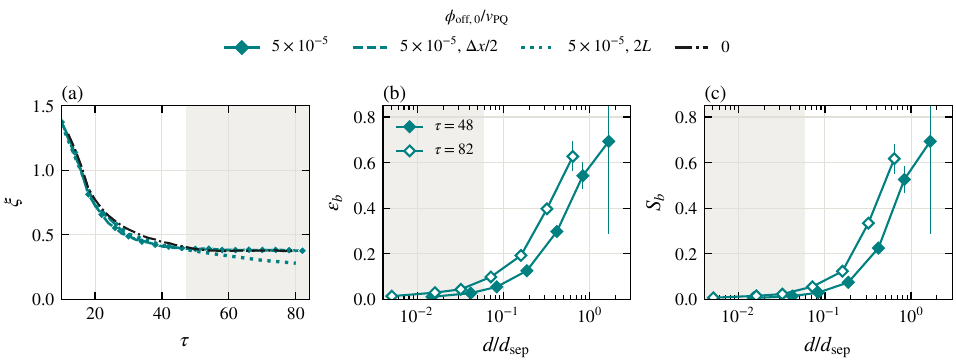}
\caption{String evolution and the spatial dependence of angular observables for $\poff=5\times10^{-5}\,\vpq$. (a) String-network density $\xi$ defined in \eq{eq:xi-definition}, measured from plaquette winding every $\Delta\tau=2$ in the production run (symbols) and every $\Delta\tau=10$ in the $\Delta x/2$ (dashed) and $2L$ (dotted) companion runs. The dash-dotted curve gives the zero-offset control, measured in the same way every $\Delta\tau=2$ for $12\le\tau\le80$. The normalization uses the radiation-era convention $t=1/(2H)$ and therefore should not be compared directly with scaling values obtained in radiation-dominated simulations. The shaded region indicates $m_\rho a\Delta x>1$ on the production lattice. (b) Coherence $\epsilon_b$ and (c) coherence-weighted occupation $S_b=\epsilon_bP_b$ as functions of the distance from the nearest string in units of the mean string separation $d_{\rm sep}$ of \eq{eq:xi-definition}, at $\tau=48$ (filled symbols) and $82$ (open symbols). The innermost point combines bins below five core radii. Error bars use the correlation-limited estimate $N_{\rm eff}=f_bV/\min(d,d_{\rm sep})^3$ for the number of independent regions per bin; this estimate is heuristic, and neighboring bins are correlated. Shading in (b) and (c) indicates $d_{\rm phys}<10\,m_\rho^{-1}$ at $\tau=48$ (at $\tau=82$ this bound lies at $d/d_{\rm sep}\simeq0.02$), where the profiles are qualitative (\aref{app:string-identification}).}
\label{fig:strings}
\end{figure}

\fref{fig:strings}(a) follows $\xi$ for the representative $5\times10^{-5}\,\vpq$ run and its resolution and box-size companions. The density varies slowly at late times in the production run, but continues to decline in the larger box. Among the four realizations of this offset, $\xi$ continues to decrease in two and varies slowly in the other two, including the production realization; at $\tau=84$ the three additional realizations give $\xi=0.21$--$0.26$ (\aref{app:realizations}). The strings therefore remain present over the observed interval, but their late-time evolution depends on the box and the realization, and their eventual fate cannot be inferred from the present simulations. Late-time string measurements are also subject to the core-resolution and finite-volume limitations discussed in \sref{subsec:numerical-reliability}.

The distance-binned measurements in \fref{fig:strings}(b,c) show stronger coherence and greater preferred-sector occupation at larger distances from the strings, so that angular alignment is most pronounced between the defects. At fixed $d/d_{\rm sep}$, $\epsilon_b$ and $S_b$ are larger at $\tau=82$ than at $\tau=48$ (for example, $\epsilon_b\simeq0.19$ at $d/d_{\rm sep}\simeq0.16$ at $\tau=82$, compared with $0.13$ at $d/d_{\rm sep}\simeq0.19$ at $\tau=48$), so the localization between the strings grows also relative to their separation. At a fixed physical distance, $\epsilon_b$ is instead lower at the later time ($0.30$ at $\tau=48$ and $0.19$ at $\tau=82$ between $50$ and $100$ core radii), because the mean physical string separation grows from about $170$ to $440$ core radii and an increasing fraction of the volume lies far from any string; the volume-averaged coherence accordingly increases from $0.33$ to $0.47$.

The zero-offset control has the same string density as the $10^{-5}\,\vpq$ run to within $7\%$ for $12\le\tau\le80$ [\fref{fig:strings}(a)] and as the $5\times10^{-5}\,\vpq$ run to within $11\%$, whereas the ratio of the $10^{-4}\,\vpq$ run to the control falls from $0.91$ at $\tau=12$ to $0.13$ at $\tau=80$. The clearest case of angular localization with only mild suppression of the strings is therefore $5\times10^{-5}\,\vpq$. In all four realizations, its string density at $\tau=48$ is $73$--$93\%$ of that of the $10^{-5}\,\vpq$ run with the same seed, while its $S_{\rm lat}$ is $3.5$--$7.7$ times larger (\tref{tab:realizations}). Here the $10^{-5}\,\vpq$ run serves as the reference, because the control is available for the production realization only. In that realization, the string density of the $5\times10^{-5}\,\vpq$ run at $\tau=80$ even coincides with that of the control, with $S_{\rm lat}\simeq0.42$ compared with $0.03$, but the box then contains only a few strings (\fref{fig:strings3d}), so the agreement is not significant at the percent level. On the saved phase planes, almost every string piercing of the $10^{-5}\,\vpq$ run has a control piercing nearby, and this correspondence weakens as the displacement increases (\aref{app:string-identification}).
The zero-offset control has the same string density as the $10^{-5}\,\vpq$ run to within $7\%$ for $12\le\tau\le80$ [\fref{fig:strings}(a)] and as the $5\times10^{-5}\,\vpq$ run to within $11\%$, whereas the ratio of the $10^{-4}\,\vpq$ run to the control falls from $0.91$ at $\tau=12$ to $0.13$ at $\tau=80$. The clearest case of angular localization with only mild suppression of the strings is therefore $5\times10^{-5}\,\vpq$. In all four realizations, its string density at $\tau=48$ is $73$--$93\%$ of that of the $10^{-5}\,\vpq$ run with the same seed, while its $S_{\rm lat}$ is $3.5$--$7.7$ times larger (\tref{tab:realizations}). Here the $10^{-5}\,\vpq$ run serves as the reference, because the control is available for the production realization only. In that realization, the string density of the $5\times10^{-5}\,\vpq$ run at $\tau=80$ even coincides with that of the control, with $S_{\rm lat}\simeq0.42$ compared with $0.03$, but the box then contains only a few strings (\fref{fig:strings3d}), so the agreement is not significant at the percent level. On the saved phase planes, almost every string piercing of the $10^{-5}\,\vpq$ run has a control piercing nearby, and this correspondence weakens as the displacement increases (\aref{app:string-identification}).

\subsection{Angular width}
\label{subsec:width-results}

The evolution of the angular width (\fref{fig:sigma-comparison}) shows that the free-propagation estimate of \sref{subsec:stringless}, $\sigma^2\propto a^{-2}$, holds only in part. For $10^{-4}\,\vpq$, the variance decreases faster, consistent with the decay of the remaining strings: between $\tau=20$ and $82$, $\sigma^2_{\rm eff}$ falls by a factor of $17$, compared with $11$ for $a^{-2}$. For the two smaller offsets, it falls only by factors of $3.4$ and $1.8$, consistent with the strings that remain. For the stringless $10^{-3}\,\vpq$ run, the variance stays below about $0.1$ for $a\gtrsim1.3$ but falls by a factor of only $4.7$, compared with $9.8$ for $a^{-2}$, indicating a contribution not described by freely propagating subhorizon modes, for example from radial oscillations or from modes comparable to the box size.

\fref{fig:sigma-comparison} also compares the measured variance with the wrapped-Gaussian variance inferred from the coherence through the mapping of \aref{app:coherence-mapping}, centered on $\bar\theta$. The two agree to within $4\%$ for the strongly localized $10^{-3}\,\vpq$ distribution. For the nearly uniform $10^{-5}\,\vpq$ distribution, both lie close to the saturation value $\pi^2/3$, so their agreement does not test the shape of the distribution. The $5\times10^{-5}$ and $10^{-4}\,\vpq$ runs exhibit tails that the wrapped Gaussian does not capture; for $5\times10^{-5}\,\vpq$ at $\tau=82$, the measured variance is about $0.94$, compared with $0.82$. These tails are not caused by the choice of reference direction, which changes the variance by at most $0.01$ for $\poff\ge5\times10^{-5}\,\vpq$.

\subsection{Late-time energy evolution}
\label{subsec:late-time}

To characterize the later evolution, we decompose the volume-averaged PQ-field energy density into kinetic, gradient, and potential contributions. With the normalization of \eq{eq:pq-field}, these are
\begin{equation}
K=\langle|\dot\phi|^2\rangle=\tfrac12\langle\dot\phi_1^2+\dot\phi_2^2\rangle,\qquad
G=\frac{1}{a^2}\langle|\nabla\phi|^2\rangle,\qquad
U=\langle V(\phi)\rangle,
\label{eq:energy-components}
\end{equation}
where dots denote derivatives with respect to cosmic time. The corresponding equation-of-state parameter is
\begin{equation}
w=\frac{K-G/3-U}{K+G+U}=\frac{K/G-1/3-U/G}{K/G+1+U/G}.
\label{eq:equation-of-state}
\end{equation}

\begin{figure}[!tbp]
\centering
\includegraphics[width=\textwidth]{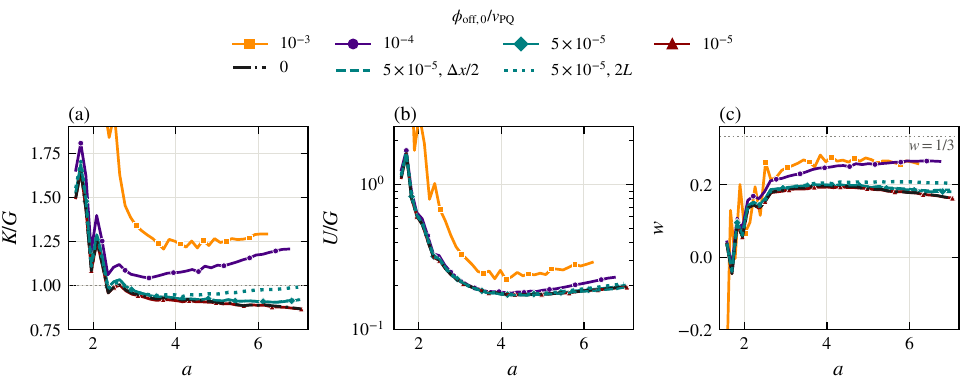}
\caption{Energy partition as a function of scale factor: (a) kinetic-to-gradient ratio $K/G$, (b) potential-to-gradient ratio $U/G$, and (c) equation-of-state parameter $w$. Quantities are averaged in windows of $\Delta\tau=2$ and displayed from $\tau=12$. Solid curves denote the production runs; the dash-dotted zero-offset control nearly overlaps the $10^{-5}\,\vpq$ run. Dashed and dotted curves correspond to the $\Delta x/2$ and $2L$ companion runs for $\poff=5\times10^{-5}\,\vpq$. For $a\lesssim2$, the $10^{-3}\,\vpq$ run falls outside the plotted ranges of (a) and (b) because its gradient energy is small. Horizontal dotted lines indicate $K/G=1$ and $w=1/3$.}
\label{fig:scaling-energy}
\end{figure}

Following the initial radial transient, the energy ratios vary slowly and depend on the displacement. Averaged over $70\le\tau\le84$, the production runs give $w\simeq0.18$ for $5\times10^{-5}\,\vpq$, $0.17$ for both $10^{-5}\,\vpq$ and the control, and $0.26$--$0.27$ for the two larger offsets; averaging also over four realizations gives $w=0.264\pm0.007$, $0.208\pm0.018$, and $0.162\pm0.022$ for $\poff/\vpq=10^{-4}$, $5\times10^{-5}$, and $10^{-5}$. In the production runs, $K/G$ lies below unity while strings remain and above unity when they become sparse or disappear; for $10^{-4}\,\vpq$, it rises from about $1.05$ to $1.2$ as the strings decay (\fref{fig:scaling-energy}). This is not a general criterion, since the three additional realizations of $5\times10^{-5}\,\vpq$ have $K/G\simeq1.02$ on average although strings remain in all of them. The more robust statement is the anticorrelation between $K/G$ and the string density: for every offset, the realization with the larger late-time $K/G$ has the smaller $\xi$ at $\tau=84$, and the correlation coefficient of the twelve runs is $-0.997$ when pooled and $-0.99$ after subtracting the mean of each offset. This is consistent with an additional gradient contribution from strings, although the energy ratios do not isolate it.

The potential energy does not become negligible: averaged over $70\le\tau\le84$, $U/G\simeq0.18$--$0.22$ for the three smaller offsets and $0.27$ for $10^{-3}\,\vpq$, which together with $K/G$ keeps $w$ below the value $1/3$ of a wave-dominated configuration [\eq{eq:equation-of-state}]. $U/G$ increases slowly at late times in every run [\fref{fig:scaling-energy}(b)], as expected if the radial excitations dilute as massive modes; since the model contains no decay channel for them, their relative contribution could continue to grow. The gradient energy redshifts like radiation for the two larger offsets, whereas the smaller offsets show an additional component that a logarithmically growing string tension accounts for only partly (\aref{app:energy-estimates}).

The momentum dependence of $K/G$ and a virial estimate (\aref{app:energy-estimates}) further suggest that long-wavelength string gradients contribute to the smaller $K/G$ when strings are present. Given the continuing decrease of $\xi$ in the larger box and in two of the four realizations of $5\times10^{-5}\,\vpq$, and the decreasing core resolution, we describe the string evolution as scaling-like over the observed interval, without claiming that an asymptotic scaling regime has been established.

\subsection{Implications for QCD initial conditions}
\label{subsec:qcd-implications}

The simulations characterize the angular distribution that the PQ field could carry into the epoch preceding the QCD potential. An imposed displacement can favor one prospective QCD sector while strings are still present, and for sufficiently large $\reff$ it can also suppress the string network itself. Both tendencies act in the direction required to alleviate the domain-wall problem. Whether they are sufficient depends on several further conditions. Even a small minority-sector population may form a connected region, and the same localized angular distribution can yield different vacuum populations for different orientations of the QCD minima relative to the preferred field direction. For $N_{\rm DW}>2$, each sector has the smaller half-width $\pi/N_{\rm DW}$, so the same angular distribution gives a lower occupation of the preferred sector than for the $N_{\rm DW}=2$ case considered here.

The displacement must also remain coherent on scales exceeding the horizon at the QCD epoch. If it originates from superhorizon modes generated during inflation, the associated isocurvature perturbations, which can survive the annihilation of the domain walls~\cite{Kitajima:2026llw}, and the dependence of the axion abundance on the mean angle must be taken into account. Numerical studies of biased domain walls with inflationary spatial correlations have likewise shown that unequal populations need not guarantee network decay~\cite{Gonzalez:2022mcx,Kitajima:2023kzu}. Moreover, the logarithm $\ln(m_\rho/H)$ reaches only about $6$ in our simulations and is much larger at the QCD epoch for phenomenologically relevant values of $\vpq$, so the string evolution cannot be extrapolated directly. Thus $S_{\rm lat}$ is a useful diagnostic of the pre-QCD field configuration rather than a criterion for solving the domain-wall problem. The subsequent formation and survival of domain walls depend on the intervening field dynamics and the emergence of the QCD potential~\cite{Press:1989yh}, which are beyond the scope of the present simulations.

The results also differ in their dependence on the simulated setup. The Gaussian description of the end of the linear stage, including the linear and quadratic responses and the use of $\reff$, depends only on the field statistics after the rollout. By contrast, the size of the nonlinear growth, the range $\reff\simeq0.15$--$0.3$ above which the string length falls well below that of the control, and the late-time values of $w$ and $K/G$ are obtained for $\vpq/m_{\rm Pl}=0.1$, an expansion driven by the PQ field, $\ln(m_\rho/H)\le6.4$, and the adopted fluctuation amplitude, and may differ for the post-inflationary QCD axion in a radiation-dominated background.

\FloatBarrier

\section{Discussion}
\label{sec:conclusions}

We have studied the breaking of the PQ symmetry for a complex scalar field that starts near the unstable symmetric origin with a homogeneous displacement $\poff$ and Gaussian fluctuations of fixed spectrum, using three-dimensional \texttt{CosmoLattice} simulations. The initial RMS fluctuation amplitude is $\phi_{{\rm rms},0}\simeq1.13\times10^{-3}\,\vpq$, and the displacements $\poff/\vpq=10^{-5}$, $5\times10^{-5}$, $10^{-4}$, and $10^{-3}$ correspond to initial displacement-to-fluctuation ratios $r_{\rm off}\simeq0.01$, $0.04$, $0.09$, and $0.9$. A zero-offset control with the same fluctuations serves as a reference, and the runs with $r_{\rm off}\simeq0.01$, $0.04$, and $0.09$ were repeated for a total of four fluctuation realizations.

During the early linear evolution, the displacement grows faster than the fluctuations, and the ratios $r_{\rm off}\simeq0.01$, $0.04$, and $0.09$ increase to $\reff\simeq0.031$, $0.15$, and $0.31$. Because the field equation is linear in this stage, the homogeneous mode and each Fourier mode of the fluctuations grow independently. The amplification factor $\Aamp_{\rm end}=\reff/r_{\rm off}\simeq3.47$ is therefore set by the background evolution and the initial fluctuation spectrum, independently of the displacement and, up to sample variance, of the fluctuation realization. Evaluated at $\reff$, the Gaussian predictions for the coherence, angular-sector occupation, and relative string density agree with the measured values shortly after the linear stage to within a few percent. In this regime, the occupation of the sector aligned with the displacement changes at linear order in $\reff$, whereas the string density decreases only at quadratic order.

The localization continues to grow during the nonlinear evolution. For $r_{\rm off}\simeq0.01$, the angular distribution remains close to uniform, and its late-time localization varies considerably between realizations. For $r_{\rm off}\simeq0.04$ and $0.09$, the coherence at intermediate times, while the string cores are still resolved, reaches on average $2.5$--$2.8$ times the Gaussian value at $\reff$, and the additional alignment develops mainly in the regions between the strings. At the same time, the string density for $r_{\rm off}\simeq0.04$ is only $7$--$27\%$ lower than for $r_{\rm off}\simeq0.01$, whereas the angular localization toward the preferred sector, as measured by the coherence-weighted occupation, is $3.5$--$7.7$ times larger, in each of the four realizations. A displacement well below the fluctuation amplitude can therefore substantially localize the angular distribution while global strings are still present. For $r_{\rm off}\simeq0.09$, by contrast, the string network decays to a few loops or disappears by the end of the simulation, depending on the realization, and for $r_{\rm off}\simeq0.9$, it does not form. The angular distribution and the string abundance thus provide complementary information about the field configuration.
The late-time evolution also depends on the displacement. Averaged over the four realizations, the equation-of-state parameter is $w=0.162\pm0.022$ and $0.208\pm0.018$ for $r_{\rm off}\simeq0.01$ and $0.04$, where strings persist, and $0.264\pm0.007$ for $r_{\rm off}\simeq0.09$, where the network has largely decayed. Over the simulated interval, the string density is reaching scaling-like behaviour, but whether it
reaches an asymptotic scaling regime remains inconclusive (\sref{subsec:late-time}). 

Our findings suggest a possible way to alleviate the axion domain-wall problem without explicit PQ breaking at late times. A sufficiently strong angular preference established before the QCD epoch could favor particular QCD vacua, provided that the remaining strings, each attached to $N_{\rm DW}$ walls, also become sufficiently sparse. In our runs, the sites outside the preferred sector form a single connected cluster on the unsmoothed lattice phases even when they occupy a small fraction of the volume, so minority vacua need not be confined to isolated regions. Our simulations start from prescribed initial conditions, assume an expansion driven by the PQ field, and do not include the QCD potential, so they do not by themselves establish a solution to the domain-wall problem, which also requires the conditions discussed in \sref{subsec:qcd-implications}. They nevertheless identify an initial homogeneous displacement as an ingredient that acts in a favorable direction, to be tested by extending the analysis to the origin of the displacement, the intervening cosmological evolution, and the QCD epoch.

\begin{acknowledgments}
The authors thank Ewan Stewart, Cem Eröncel, Zelal Barakazi, Gürcan Coşgel, Furkan Biber, and Ahmet Şekerci for the helpful discussions. 
AT, SM, and HZ made progress on this work during their stay at IBS-CTPU and would like to thank Kiwoon Choi and Won Sang Cho for their warm hospitality. SHI was supported by IBS under the project code, IBS-R018-D1. 
In this work we use CosmoLattice~\cite{Figueroa:2021yhd,Baeza-Ballesteros:2026uao,Florio:2026vde}, based on the lattice-cosmology techniques presented  in~\cite{Figueroa:2020rrl,Baeza-Ballesteros:2025tme}. The numerical calculations reported in this paper were partially performed at TUBITAK ULAKBIM, High Performance and Grid Computing Center (TRUBA resources).
\end{acknowledgments}

\appendix

\section{Coherence mapping}
\label{app:coherence-mapping}

We derive the relation between the field coherence defined in \eq{eq:epsilon-definition} and the angular concentration of the PQ field.

Writing $\phi=\rho e^{i\theta}$, let $\bar\rho=\langle\rho\rangle$ and define the fractional root-mean-square radial fluctuation by
\begin{equation}
\gamma=
\frac{\sqrt{\langle\rho^2\rangle-\bar\rho^2}}{\bar\rho}.
\end{equation}
We introduce the amplitude-weighted first circular moment,
\begin{equation}
R_\rho=
\frac{|\langle\rho e^{i\theta}\rangle|}{\bar\rho}.
\label{eq:weighted-circular-moment}
\end{equation}
Using $|\langle\phi\rangle|=\bar\rho R_\rho$ and $\phi_{\rm rms}^2=\bar\rho^2(1+\gamma^2-R_\rho^2)$, the coherence becomes
\begin{equation}
\epsilon=
\frac{R_\rho}
{R_\rho+\sqrt{1+\gamma^2-R_\rho^2}}.
\label{eq:epsilon-weighted}
\end{equation}
This relation is exact and does not require radial and angular fluctuations to be statistically independent.

When the radial and angular distributions factorize, $R_\rho=|\langle e^{i\theta}\rangle|$. Suppose further that the phase follows a wrapped-Gaussian distribution with mean direction $\bar\theta$ and underlying Gaussian variance $\sigma^2$. Its first circular moment has magnitude
\begin{equation}
\left|\langle e^{i\theta}\rangle\right|
=e^{-\sigma^2/2}.
\label{eq:angular-first-moment}
\end{equation}
Here $\sigma$ is the standard deviation of the underlying unwrapped Gaussian variable, rather than that of the phase restricted to $(-\pi,\pi]$. Substitution into \eq{eq:epsilon-weighted} gives
\begin{equation}
\epsilon=
\frac{e^{-\sigma^2/2}}
{e^{-\sigma^2/2}+\sqrt{1+\gamma^2-e^{-\sigma^2}}}.
\label{eq:epsilon-unfrozen}
\end{equation}
Solving for the effective angular width yields
\begin{equation}
\sigma_{\rm eff}^2
=-\ln\!\left[
\frac{\epsilon^2(1+\gamma^2)}
{1-2\epsilon+2\epsilon^2}
\right].
\label{eq:sigma-unfrozen}
\end{equation}
For any factorizing radial and angular distribution, this expression defines the circular standard deviation $\sigma_{\rm eff}=\sqrt{-2\ln|\langle e^{i\theta}\rangle|}$, provided the first circular moment is nonzero. The wrapped-Gaussian assumption is needed only to identify $\sigma_{\rm eff}$ with the standard deviation of an underlying unwrapped Gaussian variable. More generally, \eq{eq:sigma-unfrozen} characterizes the amplitude-weighted angular concentration, which need not coincide with that of the unweighted phase distribution when radial and angular fluctuations are correlated. The inversion requires $0<\epsilon\leq1/(1+\gamma)$, and the effective width becomes increasingly sensitive to uncertainties as the circular coherence approaches zero.

For a wrapped-Gaussian distribution, we define the principal angular displacement from the mean direction by $\vartheta=\arg[e^{i(\theta-\bar\theta)}]\in(-\pi,\pi]$. Its variance is
\begin{equation}
\langle\vartheta^2\rangle_{\rm WG}
=\frac{\pi^2}{3}
+4\sum_{k=1}^{\infty}
\frac{(-1)^k}{k^2}
e^{-k^2\sigma^2/2}.
\label{eq:wrapped-variance}
\end{equation}

\begin{figure}[!tbp]
\centering
\includegraphics[width=\textwidth]{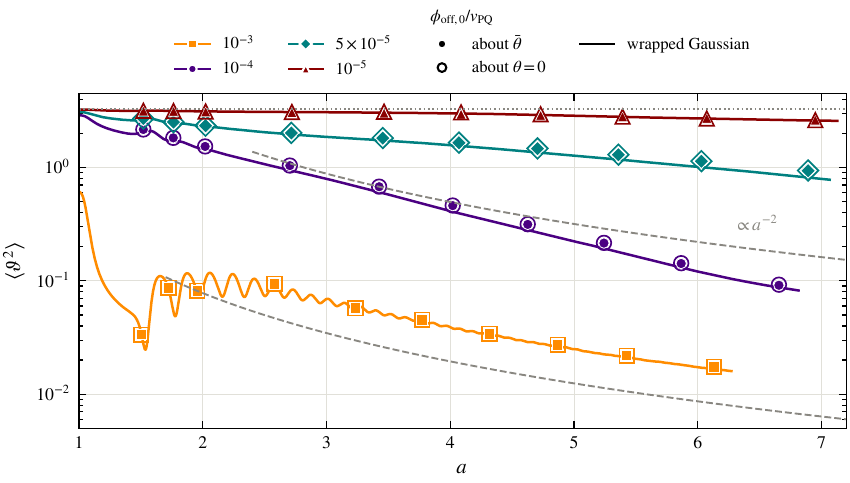}
\caption{Variance $\langle\vartheta^2\rangle$ of the phase $\theta\in(-\pi,\pi]$ as a function of the scale factor, measured from the phase histograms of the three-dimensional snapshots at $12\le\tau\le82$ about $\bar\theta$ (filled symbols) and about the offset direction (open symbols), and the corresponding variance of a wrapped Gaussian distribution, \eq{eq:wrapped-variance}, whose width $\sigma^2_{\rm eff}$ is inferred from $\elat$ and $\gamma$ of the averaged outputs through \eq{eq:sigma-unfrozen} (solid lines). From top to bottom the curves correspond to $10^{-5}$, $5\times10^{-5}$, $10^{-4}$, and $10^{-3}\,\vpq$; a uniform distribution has $\pi^2/3\simeq3.29$ (dotted line), and the two dashed lines are proportional to $a^{-2}$, drawn through the $10^{-4}\,\vpq$ point at $\tau=40$ and the $10^{-3}\,\vpq$ point at $\tau=20$, where the comparisons in \sref{subsec:width-results} start. The wrapped-Gaussian curves are centered on the mean direction $\bar\theta$; see \sref{subsec:width-results}.}
\label{fig:sigma-comparison}
\end{figure}

As $\sigma$ increases, the wrapped-Gaussian distribution spreads over the angular interval and gradually approaches a uniform distribution. Accordingly, its principal-angle variance approaches $\sigma^2$ for a narrow distribution, $\sigma\ll1$, and saturates at the uniform-angle value $\langle\vartheta^2\rangle_{\rm uniform}=(1/2\pi)\int_{-\pi}^{\pi}\vartheta^2\,d\vartheta=\pi^2/3$ as $\sigma\to\infty$. In \fref{fig:sigma-comparison}, we evaluate \eq{eq:wrapped-variance} using $\sigma=\sigma_{\rm eff}$ as a wrapped-Gaussian reference. The actual phase distribution need not follow a wrapped Gaussian, and radial and angular fluctuations may be correlated, especially near string cores. The mapping therefore provides a useful measure of angular concentration, but does not uniquely determine the angular-sector populations or the string density.

\section{Linear stage of the rollout and the homogeneous mode}
\label{app:linear}

We describe the initial rollout of the PQ field using linearized mode equations and compare their predictions with the three-dimensional lattice evolution. In the program units $\lambda=\vpq=1$, the Fourier mode of either Cartesian component satisfies
\begin{equation}
\phi_{\mathbf k}''+2\mathcal H\phi_{\mathbf k}'+\left(k^2-\frac{a^2}{2}\right)\phi_{\mathbf k}=0,
\label{eq:linear-mode}
\end{equation}
where primes denote conformal-time derivatives, $k=|\mathbf k|$, and $\mathcal H=a'/a$. During the initial vacuum-dominated stage, we approximate the scale factor by $a(\tau)=(1-\mathcal H_0\tau)^{-1}$, with $\mathcal H_0=0.0289$ for the production setup.

We introduce two independent solutions $u_k$ and $v_k$ with initial conditions $u_k(0)=1$, $u_k'(0)=0$, $v_k(0)=0$, and $v_k'(0)=1$. A mode then evolves as $\phi_{\mathbf k}(\tau)=u_k(\tau)\phi_{\mathbf k}(0)+v_k(\tau)\phi_{\mathbf k}'(0)$. Since the imposed homogeneous offset has vanishing initial velocity, its linear evolution is $\langle\phi(\tau)\rangle=\poff u_0(\tau)$. For the Gaussian fluctuations initialized as described in \sref{subsec:lattice-evolution}, the initial field and the combination $\delta\phi_{\mathbf k}'(0)+\mathcal H_0\delta\phi_{\mathbf k}(0)$ have independent variances $s^2/(2k)$ and $s^2k/2$, respectively. The fluctuation RMS and the relative amplification of the homogeneous component are therefore
\begin{equation}
\phi_{\rm rms}^2(\tau)
=\int_{|\mathbf k|\le k_{\rm cut}}\frac{d^3k}{(2\pi)^3}\,\frac{s^2}{2k}
\left[\bigl(u_k-\mathcal H_0v_k\bigr)^2+k^2v_k^2\right],\qquad
\Aamp(\tau)=u_0(\tau)\frac{\phi_{\rm rms}(0)}{\phi_{\rm rms}(\tau)}.
\label{eq:linear-amplification}
\end{equation}

For the production parameters $s=10^{-2}$ and $k_{\rm cut}=1$, the initial fluctuation amplitude is $\phi_{\rm rms}(0)\simeq1.13\times10^{-3}\,\vpq$. We define a fiducial endpoint of the linear rollout by $\phi_{\rm rms}(\tau_{\rm end})=0.4\,\vpq$, which gives $\tau_{\rm end}=9.90$ and $\Aamp_{\rm end}=3.47$. This endpoint is a comparison convention rather than a sharp boundary of linear validity. The linear amplification agrees with the corresponding lattice result to within $0.7\%$ through $\tau=11$, while the fluctuation RMS agrees to better than $1\%$ through $\tau=9$. The effective offset-to-fluctuation ratio used in the Gaussian-field predictions is thus $\reff=\Aamp_{\rm end}r_{\rm off}$.

The value of $\Aamp_{\rm end}$ is specific to the adopted spectrum. Modes with $k$ near or above the instability scale contribute to $\phi_{\rm rms}(0)$ but little to $\phi_{\rm rms}(\tau_{\rm end})$, so that $\Aamp_{\rm end}$ is approximately proportional to $\phi_{\rm rms}(0)\propto k_{\rm cut}$. Repeating the linear calculation with $k_{\rm cut}=0.5$ and $2$ at fixed $s$ gives $\Aamp_{\rm end}=1.78$ and $6.94$, respectively, whereas $\reff$ at fixed $\poff$ changes by less than $3\%$. We therefore use $\reff$, rather than $\Aamp_{\rm end}$ or $r_{\rm off}$ separately, when comparing the offsets.

A separate homogeneous-field calculation distinguishes two limiting rollout mechanisms. For the largest offset, $\poff=10^{-3}\,\vpq$, the homogeneous field reaches $|\langle\phi\rangle|=0.9\,\vpq$ at $\tau\simeq9.70$, in agreement with the lattice evolution. For the three smaller offsets, the homogeneous field alone would reach this amplitude later, whereas the lattice mean radial amplitude $\langle|\phi|\rangle$ reaches $0.9\,\vpq$ at $\tau\simeq11.2$. Thus the initial departure from the origin is predominantly fluctuation-driven for the smaller offsets, while the homogeneous component dominates the rollout at the largest offset. Here $|\langle\phi\rangle|$ and $\langle|\phi|\rangle$ denote different observables.

A nonzero initial homogeneous velocity can modify the growing-mode amplitude. In the linear regime, $\bar\phi(\tau)=u_0(\tau)\bar\phi(0)+v_0(\tau)\bar\phi'(0)$, with $v_0/u_0\simeq1.33$ for $\tau\gtrsim5$ in the production setup. Consequently, the growing mode depends on $\bar\phi(0)+1.33\,\bar\phi'(0)$, with the derivative expressed in program conformal-time units. In particular, a small instantaneous displacement during a large coherent oscillation need not correspond to the initially stationary offset adopted in our simulations.

\section{String identification and spatial analysis}
\label{app:string-identification}

We identify global strings from the winding of the PQ phase around elementary lattice plaquettes. For each oriented elementary square face (plaquette) $\square$ of the cubic lattice, we sum the phase differences along its four links, reduced to the principal interval $(-\pi,\pi]$ through the function $\wrap$ introduced in \sref{subsec:observables}. The integer winding number is
\begin{equation}
n_\square=\frac{1}{2\pi}\sum_{\langle ij\rangle\in\partial\square}\wrap\bigl(\theta_j-\theta_i\bigr),
\label{eq:plaquette-winding}
\end{equation}
where $\partial\square$ is the oriented boundary of the plaquette and $i,j$ label adjacent lattice sites. For generic phase differences, the four-link winding number takes the values $n_\square=0,\pm1$. A nonzero winding indicates that a string pierces the plaquette, provided the phase is sufficiently resolved along its links~\cite{Fleury:2015aca,Hindmarsh:2021vih}. We estimate the comoving string length as $\ell=(2/3)\Delta x\sum_\square|n_\square|$, where $\Delta x$ is the comoving lattice spacing and the geometrical factor $2/3$ corrects the directional overcounting of a plaquette-based length estimator for an approximately isotropic network~\cite{Fleury:2015aca}.

We characterize the network by its dimensionless string-length density $\xi$ and mean comoving string separation $d_{\rm sep}$,
\begin{equation}
\xi=\frac{\ell_{\rm phys}}{V_{\rm phys}}\left(\frac{1}{2H}\right)^2=\frac{\ell}{4V\mathcal H^2},\qquad d_{\rm sep}=\left(\frac{V}{\ell}\right)^{1/2},
\label{eq:xi-definition}
\end{equation}
where $V=L^3$ is the comoving box volume, $\ell_{\rm phys}=a\ell$, $V_{\rm phys}=a^3V$, $H$ is the physical Hubble rate, and $\mathcal H=aH$ is its conformal counterpart in program units. Consequently, $d_{\rm sep}\mathcal H=(4\xi)^{-1/2}$. We use $1/(2H)$ as a reference time to retain the conventional radiation-era normalization; it is not identified with the actual cosmic time in our self-consistently evolving background. For a background with constant equation-of-state parameter $w$, replacing this reference time by $2/[3(1+w)H]$ would multiply $\xi$ by $[4/(3(1+w))]^2$. The chosen convention is therefore kept fixed in comparisons between runs. Equivalently, $\xi_H\equiv\ell_{\rm phys}H^{-2}/V_{\rm phys}=4\xi$ is independent of this convention.

The initial field provides a direct check of this estimator because its Gaussian statistics and homogeneous offset are specified. For the seeded spectrum, $\langle k^2\rangle=k_{\rm cut}^2/2$, and the measured lengths at $\tau=0$ are $0.5$--$0.7\%$ below the Gaussian zero-line expression \eq{eq:zero-density} for the three smaller offsets. Relative to the $10^{-5}\,\vpq$ run, the measured length ratios are $0.4557$, $0.9915$, and $0.9977$ for offsets $10^{-3}$, $10^{-4}$, and $5\times10^{-5}\,\vpq$, compared with the Gaussian values $0.4566$, $0.9923$, and $0.9981$.

Individual strings are reconstructed by joining pierced plaquettes through their neighboring lattice cubes, which distinguishes closed loops from strings with nonzero winding around the periodic box. The latter should not automatically be identified with infinite strings in an unbounded space. In the production realization at $\tau=12$, such strings contain approximately $61\%$ and $59\%$ of the string length for the $5\times10^{-5}\,\vpq$ and $10^{-5}\,\vpq$ runs, respectively, whereas for $10^{-4}\,\vpq$ they disappear early and the remaining strings are closed loops. At later times, the classification becomes sensitive to the finite box because the number of long strings is small. The configurations at $\tau=12$, $48$, and $82$ are shown in \fref{fig:strings3d}.

For the distance profiles in \fref{fig:strings}(b,c), we group sites into bins according to their distance from the nearest string and evaluate the occupation $P_b$ and coherence $\epsilon_b$ in each bin, using $2\times10^7$ sampled sites per snapshot. The coherence uses the approximation $\phi_{{\rm rms},b}^2\simeq\langle|\phi|\rangle_b^2-|\langle\phi\rangle_b|^2$, which neglects the radial variance within the bin, so the innermost profiles should be treated as qualitative. At $\tau=48$, the coherence at distances of $50$--$100$ core radii is approximately $0.30$ for $5\times10^{-5}\,\vpq$ and $0.06$ for $10^{-5}\,\vpq$, although the two runs have similar string densities and median distances from the strings. The difference in their angular populations therefore cannot be attributed solely to the number or separation of strings.

For position comparisons with the zero-offset control, string piercings are identified on the two stored phase planes, $z=15\,\Delta x$ and $z=L/2$, from phases recovered from stored images; the net winding on each plane vanishes, as required by periodicity. A piercing is counted as matched if the other run has a piercing of the same winding on the same plane within $d_{\rm sep}/4$. Of the $10^{-5}\,\vpq$ piercings, $95\%$, $96\%$, and $84\%$ are matched by control piercings at $\tau=12$, $20$, and $30$ ($186$, $74$, and $38$ piercings), and all are matched from $\tau=40$ to $82$ ($10$--$18$ piercings), compared with $4$--$7\%$ for uniformly placed piercings. For $5\times10^{-5}\,\vpq$, the matched fraction decreases from $74\%$ at $\tau=12$ to $21\%$ at $\tau=48$ and $0$ at $\tau=82$, and for $10^{-4}\,\vpq$ from $45\%$ at $\tau=12$ to $0$ from $\tau=48$ on. A three-dimensional comparison of string positions is not performed here.

\subsection*{Spectral and energetic estimates of the string contribution}
\label{app:energy-estimates}

The kinetic-to-gradient ratio can be resolved by comoving wave number using the stored field and velocity spectra. At $\tau=48$ and $82$, the runs with persistent strings have a kinetic deficit concentrated in long-wavelength modes, whereas shorter modes approach a ratio near unity. This is compatible with comparatively static gradients associated with the strings, but the spectral decomposition alone does not uniquely assign energy to string fields and propagating excitations.

A complementary virial estimate separates the potential energy into radial excitations, $U_{\rm rad}$, and string cores, $U_{\rm core}$. Approximating the freely propagating angular contribution by $K\simeq G_{\rm rad}$, the radial oscillations by $K_{\rm rad}\simeq U_{\rm rad}$, and the remaining string contribution by a gradient energy $G_{\rm str}$ gives
\begin{equation}
\frac{G_{\rm str}}{G}\simeq1+\frac{U}{G}-\frac{K}{G}-\frac{U_{\rm core}}{G}.
\label{eq:virial}
\end{equation}
At $\tau=48$, this yields a string-associated gradient fraction of about $0.21$--$0.26$ for the two smallest offsets, compared with about $0.07$--$0.10$ for $10^{-4}\,\vpq$, where the ranges correspond to $U_{\rm core}/G$ between zero and an adopted estimate of $0.035$. For the stringless $10^{-3}\,\vpq$ run, the combination $1+U/G-K/G$ is $-0.007$ at $\tau=48$ and $-0.003$ at $\tau=82$, consistent with zero, which provides a null check of the estimate. It is an approximate diagnostic rather than an exact separation of field components.

The late-time gradient energy can also be compared with two limiting behaviors. Freely propagating relativistic fluctuations give $G\propto a^{-4}$, so that $\mathcal G_4\equiv a^4G$ approaches a constant. A string energy $\rho_{\rm str}\simeq4\xi\mu_{\rm eff}H^2$ with $\mu_{\rm eff}\simeq2\pi\vpq^2\ln(m_\rho/H)$ and constant $\xi$ instead motivates $\mathcal G_{\log}\equiv a^4G/\ln(m_\rho/H)$. Over $70\le\tau\le84$, $\mathcal G_4$ is constant to within $1\%$ for $\poff/\vpq=10^{-3}$ and $10^{-4}$, whereas it still increases by $1$--$7\%$ for $5\times10^{-5}$ and by $8$--$15\%$ for $10^{-5}$ across the four realizations. Dividing by $\ln(m_\rho/H)$, which increases from $3.5$ to $6.4$ over the run, changes $\mathcal G_{\log}$ by between $-4\%$ and $+1\%$ for $5\times10^{-5}$, but it still increases by $2$--$9\%$ for $10^{-5}$ and decreases by about $5\%$ for the two larger offsets. The additional gradient energy of the smaller offsets is thus compatible with a contribution that grows with the logarithm of the string tension, but $G$ also contains propagating waves, so this comparison does not by itself establish scaling.

\section{Numerical reliability}
\label{app:reliability}

\subsection{Resolved scales and time integration}

All production runs use identical fluctuations and different homogeneous offsets. The populated modes, $k\le1$, and the unstable modes, $k\lesssim0.71$--$1.05$ during the rollout, lie well below the lattice Nyquist wave number $k_{\rm Nyq}\simeq12.6$. The physical radial-core width is of order $m_\rho^{-1}$, or $(m_\rho a\Delta x)^{-1}=4/a$ lattice spacings on the production grid. The commonly used condition $m_\rho a\Delta x\lesssim1$ is satisfied through $\tau\simeq47$~\cite{Gorghetto:2018myk,Hindmarsh:2021vih}, while the refined grid retains $m_\rho a\Delta x\le0.88$ throughout. The more restrictive requirement of two spacings across the core is satisfied only until approximately $\tau=20$ on the production grid~\cite{Jia:2024zeu}. The box contains $L\mathcal H=3.23$ Hubble lengths per side at $\tau=48$ and $2.09$ at the final time $\tau_{\max}=L/2$, corresponding to approximately $34$ and $9$ Hubble volumes.

With $\Delta\tau=0.01$, the highest lattice frequency is sampled by at least $22$ time steps per period on both grids. We monitor the first Friedmann equation, $(a')^2=\tfrac13(f_*/m_{\rm Pl})^2a^4\rho_{\rm PQ}$ with $\rho_{\rm PQ}=K+G+U$, through the residual $\Delta_{\rm F}$, defined as the difference between its two sides divided by their sum. This equation is not directly imposed by the evolution scheme~\cite{Figueroa:2020rrl,Figueroa:2021yhd}. The residual remains below $1.5\times10^{-6}$ in the production runs, $1.6\times10^{-6}$ in the larger box, and $2.3\times10^{-6}$ on the refined grid [\fref{fig:reliability}(a)].

\subsection{Resolution, box size, and finite-volume mean field}

\begin{figure}[!tbp]
\centering
\includegraphics[width=0.85\textwidth]{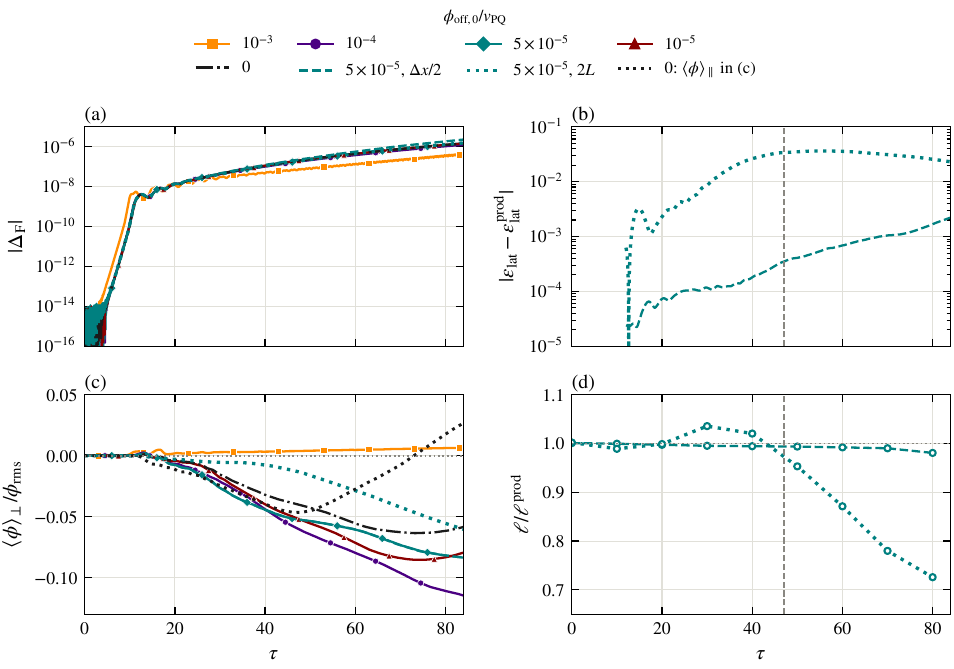}
\caption{Numerical checks of the simulations. (a) Relative first-Friedmann-equation residual $|\Delta_{\rm F}|$ for all runs. (b) Difference in coherence between each companion run and the production run with $\poff=5\times10^{-5}\,\vpq$. (c) Mean-field component perpendicular to the offset direction, divided by $\phi_{\rm rms}$; for the zero-offset control, both fixed Cartesian components are shown. At $\tau=48$ each component of the control is about $-0.04$; the modulus $|\langle\phi\rangle|/\phi_{\rm rms}\simeq0.06$ quoted in the text combines the two. (d) String length per unit comoving volume in the companion runs relative to that of the production run. The vertical dashed lines indicate the time $\tau\simeq47.1$ at which $m_\rho a\Delta x=1$ on the production lattice.}
\label{fig:reliability}
\end{figure}

The resolution test evolves the same continuum fluctuations with half the lattice spacing. The difference in coherence stays below $10^{-4}$ through $\tau\simeq20$ and reaches $3.5\times10^{-4}$ at $\tau\simeq47$ and $2.2\times10^{-3}$ at the final time [\fref{fig:reliability}(b)]. Assuming a quadratic leading spatial error, the corresponding Richardson estimate of the error on the production grid is at most $3.0\times10^{-3}$. The string length differs by $0.6\%$ at $\tau=40$ and $1.9\%$ at $\tau=80$ [\fref{fig:reliability}(d)], and the potential-energy fraction, which includes string-core energy, by up to $3\%$.

The larger-volume run has $L=336$ at the production spacing and a different fluctuation realization, so its comparison with the production run combines box-size sensitivity and realization dependence. The largest coherence difference is $0.036$, near $\tau=55$. The string length agrees to within $5\%$ up to $\tau\simeq50$, after which the difference grows to approximately $27\%$ at $\tau=80$, when the larger box gives $\xi=0.28$ compared with $0.38$ in the production volume. The string density has therefore not converged to a common late-time value.

The zero-offset control measures the mean field generated by the nonlinear evolution of one finite-volume realization. Its ratio $|\langle\phi\rangle|/\phi_{\rm rms}$ is at most $10^{-4}$ through $\tau=10$ and reaches $0.03$ at $\tau=30$ and $0.06$ at $\tau=48$ and $82$ [\fref{fig:reliability}(c)], corresponding to a coherence of approximately $0.06$ at late times. At $\tau=48$, the mean-field component perpendicular to the offset is about $-0.053\,\phi_{\rm rms}$ for both $5\times10^{-5}$ and $10^{-5}\,\vpq$, compared with $-0.041\,\phi_{\rm rms}$ in the control, so subtracting the control mean does not exactly isolate the offset-driven evolution beyond the linear stage.

\begin{figure}[!tbp]
\centering
\includegraphics[width=\textwidth]{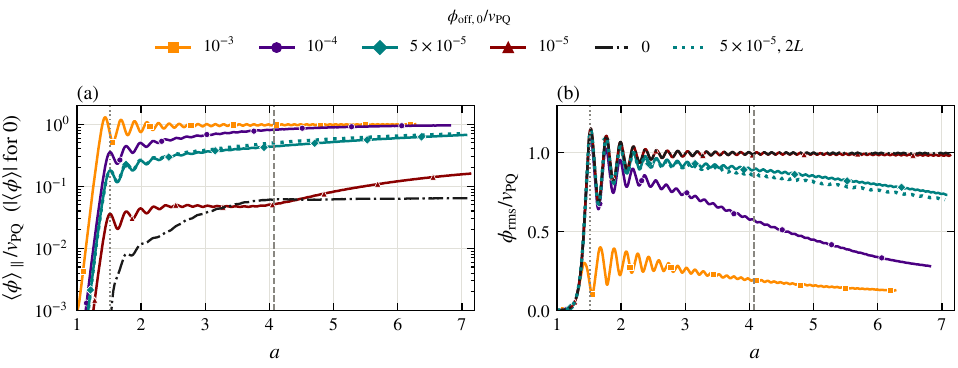}
\caption{(a) Mean-field component along the offset, $\langle\phi\rangle_\parallel$, and (b) RMS fluctuation amplitude $\phi_{\rm rms}$, both in units of $\vpq$, from the volume-averaged outputs. For the zero-offset control (dash-dotted), (a) shows the modulus $|\langle\phi\rangle|$. The dotted curves give the $2L$ companion of the $5\times10^{-5}\,\vpq$ run. Vertical dotted and dashed lines mark $\tau=12$ and $48$.}
\label{fig:meanfield}
\end{figure}

\fref{fig:meanfield} separates the two contributions to the growth of $\elat$ discussed in \sref{subsec:population-results}; between $\tau\simeq20$ and $48$, $\phi_{\rm rms}$ stays nearly constant for $10^{-5}\,\vpq$ and the control. For $5\times10^{-5}\,\vpq$, the $2L$ companion has $\langle\phi\rangle_\parallel/\vpq=0.50$ at $\tau=48$, compared with $0.44$ in the production box, with $\phi_{\rm rms}$ agreeing to within $4\%$; since the companion also changes the realization, this difference is not an isolated finite-volume effect.

\section{Fluctuation realizations}
\label{app:realizations}

For $\poff/\vpq=10^{-4}$, $5\times10^{-5}$, and $10^{-5}$, we repeated the production simulations with the three additional random seeds listed in \tref{tab:run-parameters}, keeping all other parameters unchanged. Three-dimensional configurations were stored at $\tau=0,12,\dots,72$ and at the final time $\tau=84$, and analyzed with the same estimators as the production runs. The residual $|\Delta_{\rm F}|$ remains below $2\times10^{-6}$ in all additional runs.

\begin{table}[!tbp]
\centering
\small
\setlength{\tabcolsep}{6pt}
\begin{tabular}{cccccc}
\toprule
$\poff/\vpq$ & $\tau$ & $\elat$ & $S_{\rm lat}$ & $\Pvac$ & $\xi$ \\
\midrule
\multirow{2}{*}{$10^{-4}$} & 48 & $0.588\pm0.044$ & $0.570\pm0.052$ & $0.968\pm0.015$ & $0.173\pm0.031$ \\
 & 84 & $0.765\pm0.030$ & $0.763\pm0.033$ & $0.997\pm0.004$ & $0.045\pm0.034$ \\
\midrule
\multirow{2}{*}{$5\times10^{-5}$} & 48 & $0.371\pm0.044$ & $0.305\pm0.051$ & $0.818\pm0.041$ & $0.381\pm0.053$ \\
 & 84 & $0.551\pm0.083$ & $0.517\pm0.103$ & $0.934\pm0.042$ & $0.270\pm0.072$ \\
\midrule
\multirow{2}{*}{$10^{-5}$} & 48 & $0.094\pm0.042$ & $0.054\pm0.028$ & $0.560\pm0.035$ & $0.459\pm0.052$ \\
 & 84 & $0.185\pm0.081$ & $0.121\pm0.065$ & $0.635\pm0.072$ & $0.436\pm0.096$ \\
\bottomrule
\end{tabular}
\caption{Mean and sample standard deviation $\sigma_{\rm seed}$ of the observables over four fluctuation realizations, the production realization (seed $9$) and three additional seeds, at $\tau=48$ and at the final time $\tau=84$. $\Pvac$ and $S_{\rm lat}$ use $N_{\rm DW}=2$, and $\xi$ is defined in \eq{eq:xi-definition}. Seed $9$ is used in all figures except \fref{fig:realizations}.}
\label{tab:realization-mean}
\end{table}

\begin{figure}[!tbp]
\centering
\includegraphics[width=\textwidth]{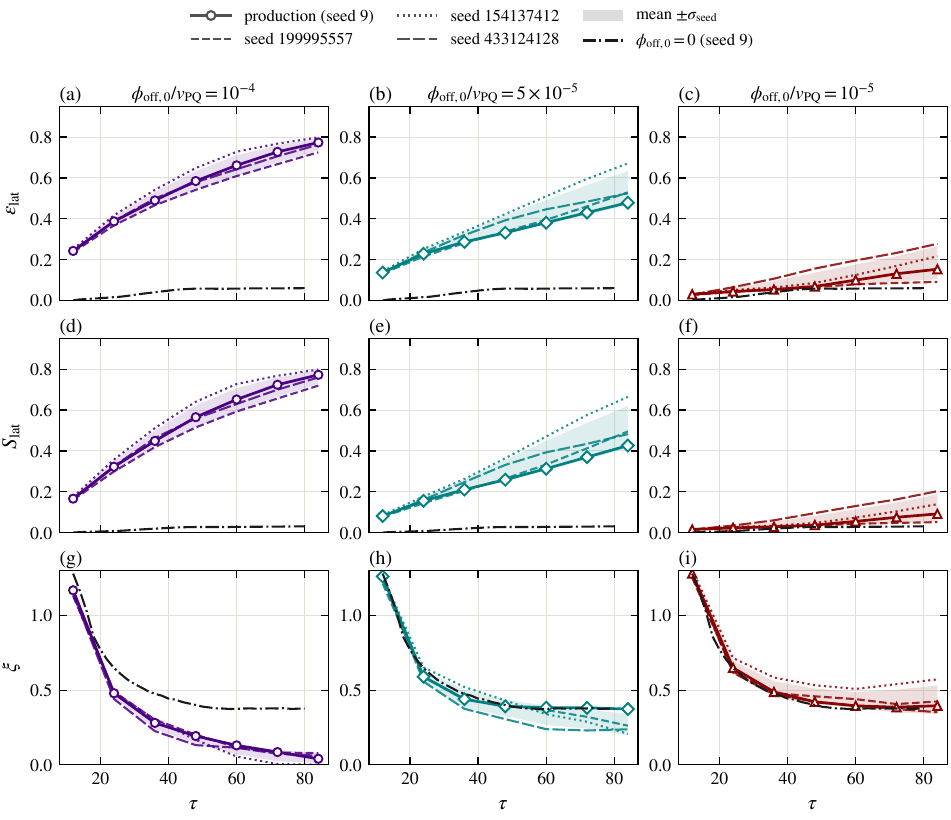}
\caption{Coherence $\elat$ (top), coherence-weighted occupation $S_{\rm lat}$ (middle), and string-length density $\xi$ (bottom) for $\poff/\vpq=10^{-4}$, $5\times10^{-5}$, and $10^{-5}$ (columns), measured on the three-dimensional configurations at $\tau=12,24,\dots,84$. Solid curves with open symbols denote the production realization and dashed curves the three additional realizations; the shaded band spans the mean $\pm\sigma_{\rm seed}$ over the four realizations. The dash-dotted curves give the zero-offset control with the production realization, measured every $\Delta\tau=2$ for $12\le\tau\le80$.}
\label{fig:realizations}
\end{figure}

The mean and spread over the four realizations are given in \tref{tab:realization-mean}, the individual values in \tref{tab:realizations}, and the time dependence in \fref{fig:realizations}.

\begin{table}[!tbp]
\centering
\small
\setlength{\tabcolsep}{6pt}
\begin{tabular}{ccccccc}
\toprule
$\poff/\vpq$ & $\tau$ & seed & $\elat$ & $S_{\rm lat}$ & $\Pvac$ & $\xi$ \\
\midrule
\multirow{8}{*}{$10^{-4}$} & \multirow{4}{*}{48} & 9 (prod.) & 0.585 & 0.565 & 0.966 & 0.193 \\
 &  & 199995557 & 0.542 & 0.515 & 0.951 & 0.202 \\
 &  & 154137412 & 0.648 & 0.641 & 0.988 & 0.167 \\
 &  & 433124128 & 0.579 & 0.559 & 0.966 & 0.132 \\
\cmidrule(l){2-7}
 & \multirow{4}{*}{84} & 9 (prod.) & 0.773 & 0.773 & 0.999 & 0.040 \\
 &  & 199995557 & 0.726 & 0.720 & 0.992 & 0.078 \\
 &  & 154137412 & 0.798 & 0.798 & 1.000 & 0.000 \\
 &  & 433124128 & 0.763 & 0.760 & 0.996 & 0.061 \\
\midrule
\multirow{8}{*}{$5\times10^{-5}$} & \multirow{4}{*}{48} & 9 (prod.) & 0.332 & 0.259 & 0.781 & 0.391 \\
 &  & 199995557 & 0.337 & 0.265 & 0.785 & 0.397 \\
 &  & 154137412 & 0.423 & 0.364 & 0.861 & 0.431 \\
 &  & 433124128 & 0.393 & 0.332 & 0.844 & 0.306 \\
\cmidrule(l){2-7}
 & \multirow{4}{*}{84} & 9 (prod.) & 0.479 & 0.426 & 0.890 & 0.373 \\
 &  & 199995557 & 0.530 & 0.495 & 0.936 & 0.262 \\
 &  & 154137412 & 0.671 & 0.665 & 0.990 & 0.207 \\
 &  & 433124128 & 0.525 & 0.482 & 0.919 & 0.238 \\
\midrule
\multirow{8}{*}{$10^{-5}$} & \multirow{4}{*}{48} & 9 (prod.) & 0.069 & 0.037 & 0.538 & 0.421 \\
 &  & 199995557 & 0.066 & 0.036 & 0.539 & 0.459 \\
 &  & 154137412 & 0.086 & 0.047 & 0.551 & 0.533 \\
 &  & 433124128 & 0.156 & 0.096 & 0.611 & 0.422 \\
\cmidrule(l){2-7}
 & \multirow{4}{*}{84} & 9 (prod.) & 0.153 & 0.092 & 0.600 & 0.396 \\
 &  & 199995557 & 0.091 & 0.051 & 0.565 & 0.424 \\
 &  & 154137412 & 0.217 & 0.139 & 0.643 & 0.572 \\
 &  & 433124128 & 0.278 & 0.203 & 0.731 & 0.352 \\
\bottomrule
\end{tabular}
\caption{Observables of the individual fluctuation realizations at $\tau=48$ and $84$. Seed $9$ is the production realization.}
\label{tab:realizations}
\end{table}

Because each seed is shared by all offsets, we evaluate the scatter of the differences between offsets from the paired differences realization by realization. At $\tau_{\max}$ it is $0.071$ ($10^{-4}/5\times10^{-5}$) and $0.098$ ($5\times10^{-5}/10^{-5}$) for $\elat$, and $0.042$ and $0.081$ for $\Pvac$. The mean differences of $\elat$ and $S_{\rm lat}$ between neighboring offsets exceed twice this scatter at all stored times; the same holds for $\Pvac$ except for the pair $10^{-4}/5\times10^{-5}$ at $\tau_{\max}$, where $\Pvac$ of the larger offset saturates near unity.

During the rollout, the realizations agree to within a few percent in all observables. The spread develops during the nonlinear evolution, and its origin differs between offsets. For $10^{-5}\,\vpq$, the realizations differ mainly in the magnitude and direction of the mean field: the standard deviation of $\ln|\langle\phi\rangle|$ over the four realizations is $0.44$--$0.55$ for $\tau\ge48$, and the direction of $\langle\phi\rangle$ at $\tau=84$ ranges from $-40^\circ$ to $+21^\circ$ relative to the displacement, while $\phi_{\rm rms}$ agrees to within $3\%$. The fluctuation-induced mean is thus comparable to the imposed displacement. For $10^{-4}\,\vpq$, the late-time spread is mainly in $\phi_{\rm rms}$, whose logarithm has a standard deviation of $0.13$--$0.18$ for $\tau\ge48$, while the mean field agrees to within $1.5\%$ and its direction to within $4^\circ$ at $\tau=84$; the $5\times10^{-5}\,\vpq$ runs are intermediate, with directions within $10^\circ$. For the two larger offsets, more than $85\%$ of the spread in $\phi_{\rm rms}^2$ arises from modes with $k<0.1$ from $\tau\simeq36$ onward, whose wavelengths exceed about a third of the box. The late-time realization dependence is therefore associated with the largest scales in the simulation volume and is part of the finite-volume limitation discussed in \sref{subsec:numerical-reliability}.

The string-length density also depends on the realization at late times. No string remains at $\tau=84$ in one realization of the $10^{-4}\,\vpq$ run. For $5\times10^{-5}\,\vpq$, $\xi$ continues to decrease between $\tau=60$ and $84$ in two of the additional realizations, reaching $0.262$ and $0.207$, while it varies slowly in the third ($0.238$ at $\tau=84$) and in the production realization ($0.373$). Slow late-time evolution is therefore not unique to the production realization, but its level differs between realizations. For $10^{-5}\,\vpq$, $\xi$ in one realization (seed $154137412$) even increases at late times, from about $0.51$ at $\tau=60$ to $0.572$ at $\tau=84$.

The late-time energy partition varies accordingly. Averaged over $70\le\tau\le84$, $K/G=1.18\pm0.03$, $0.99\pm0.06$, and $0.85\pm0.06$ for the three offsets in order of decreasing displacement; the corresponding values of $w$ are given in \sref{subsec:late-time}. The production $5\times10^{-5}\,\vpq$ run has $w=0.183$ and $K/G=0.91$, the lowest values among its four realizations.

\bibliographystyle{apsrev4-2}
\bibliography{references}

\end{document}